\documentclass[sigconf,nonacm]{acmart}

\setcopyright{none}

\usepackage{graphicx} 
\usepackage{adjustbox}
\usepackage{url}
\usepackage{tikz}
\usepackage{siunitx}
\usetikzlibrary{arrows.meta, positioning,shapes.geometric, calc, fit, backgrounds}
\usepackage{amsmath}
\usepackage{cleveref}
\usepackage{subcaption}
\usepackage{pgfplots}
\usepackage{pgfplotstable}
\usepgfplotslibrary{groupplots}
\usepackage{enumitem}
\usepackage{xspace}
\usepackage{algorithm}
\usepackage{algpseudocode}
\usepackage[LGR,T1]{fontenc}
\usepackage{textgreek}
\usepackage[inkscapelatex=false]{svg}
\usepackage{placeins}

\def\BibTeX{{\rm B\kern-.05em{\sc i\kern-.025em b}\kern-.08em
    T\kern-.1667em\lower.7ex\hbox{E}\kern-.125emX}}

\usepackage{booktabs}
\usepackage{makecell}
\usepackage{pifont}  

\newif\ifshowcomments
\showcommentsfalse 

\ifshowcomments
    \newcommand{\prashant}[1]{{\scriptsize \textcolor{red}{Prashant: {#1}}}}
    \newcommand{\hunter}[1]{{\scriptsize \textcolor{blue}{Hunter: {#1}}}}
    \newcommand{\zikun}[1]{{\scriptsize \textcolor{purple}{Zikun: {#1}}}}
    \newcommand{\todo}[1]{{\scriptsize \textcolor{orange}{\textbf{TODO:} {#1}}}}
\else
    \newcommand{\prashant}[1]{}
    \newcommand{\hunter}[1]{}
    \newcommand{\zikun}[1]{}
    \newcommand{\todo}[1]{}
\fi

\newif\ifshowrevisions
\showrevisionsfalse 

\ifshowrevisions
    
\else
    
\fi

\usepackage{xcolor}
\newif\ifshownewtext
\shownewtextfalse
\ifshownewtext
    
    \newenvironment{newcontent}{\color{blue}}{}
\else

\fi

\pgfplotsset{compat=1.18}

\usepackage[subtle]{savetrees}

\newcommand{\para}[1]{\smallskip\noindent\textbf{#1.}}

\newcommand{\sysname}{Andes\xspace}
\newcommand{\stf}{CUDASTF\xspace}

\title{Andes: Efficient Dynamic Tasking on GPUs}

\author{Hunter McCoy}
\affiliation{%
  \institution{Northeastern University}
  \city{Boston}
  \state{Massachusetts}
  \country{USA}}
\email{mccoy.hu@northeastern.edu}

\author{Prashant Pandey}
\affiliation{%
  \institution{Northeastern University}
  \city{Boston}
  \state{Massachusetts}
  \country{USA}}
\email{p.pandey@northeastern.edu}

\renewcommand{\shortauthors}{McCoy and Pandey}

\begin{document}


\definecolor{cudaSTFcol}{HTML}{1D3557}
\definecolor{cudacol}{HTML}{ADB5BD}
\definecolor{andescol}{HTML}{E63946}
\definecolor{iriscol}{HTML}{2A9D8F}
\definecolor{kokkoscol}{HTML}{457B9D}
\definecolor{legioncol}{HTML}{6A4C93}
\definecolor{taskflowcol}{HTML}{52B788}
\definecolor{mustardcol}{HTML}{E9C46A}
\definecolor{starpucol}{HTML}{A23B72}

\definecolor{exeC}{HTML}{2563EB}    
\definecolor{insC}{HTML}{16A34A}    
\definecolor{recC}{HTML}{D97706}    
\definecolor{defC}{HTML}{6A4C93}    
\definecolor{poolC}{HTML}{16A34A}   
\definecolor{taskC}{HTML}{D97706}   
\definecolor{fuseC}{HTML}{2A9D8F}   

\tikzset{
  taskSplit/.style={regular polygon, regular polygon sides=3, fill=recC!55,
                    draw=recC!62!black, inner sep=0, line width=0.6pt},
  taskCombine/.style={regular polygon, regular polygon sides=3, shape border rotate=180,
                    fill=recC!55, draw=recC!62!black, inner sep=0, line width=0.6pt},
  taskMul/.style  ={fill=kokkoscol!50, draw=kokkoscol!68!black,
                    inner sep=0, line width=0.6pt},
  taskAdd/.style  ={circle, fill=legioncol!46, draw=legioncol!64!black,
                    inner sep=0, line width=0.6pt},
  kbox/.style     ={rounded corners=2pt, fill=black!5, draw=black!32, line width=0.5pt},
  fusehi/.style   ={fill=fuseC!16, rounded corners=2pt, draw=fuseC!62!black,
                    dashed, line width=0.6pt},
}

\pgfplotsset{
  cudaSTFLineStyle/.style = {color = cudaSTFcol, mark = star},
  cudaLineStyle/.style = {color=cudacol, mark = square*},
  andesLineStyle/.style = {color=andescol, mark = oplus*},
  cudaSTFStyle/.style = {fill = cudaSTFcol, draw=cudaSTFcol!90!black},
  cudaStyle/.style = {fill = cudacol, draw=cudacol!90!black},
  andesStyle/.style = {fill = andescol, draw=andescol!90!black},
  irisStyle/.style = {fill = iriscol, draw=iriscol!90!black},
  kokkosStyle/.style = {fill = kokkoscol, draw=kokkoscol!90!black},
  legionStyle/.style = {fill = legioncol, draw=legioncol!90!black},
  taskflowStyle/.style = {fill = taskflowcol, draw=taskflowcol!90!black},
  mustardStyle/.style = {fill = mustardcol, draw=mustardcol!90!black},
  starpuStyle/.style = {fill = starpucol, draw=starpucol!90!black}
}

%

\pgfplotstableread[col sep=comma,row sep=crcr]{
benchmark,h200,rtx6000\\
N-Queens,8.585,3.374\\
SpGEMM,25.631,4.911\\
MST,64.173,27.662\\
SSSP,4.877,5.823\\
PageRank,21.0,23.85\\
TriangleCounting,98.275,72.614\\
PrimeSieve,24.002,7.680\\
Karatsuba,310.798,24.335\\
RadixTree,115.551,12.198\\
SmithWaterman,190.882,32.326\\
Fibonacci,3.869,0.635\\
Miniweather,1441,6754.418\\
}\tblandes

\pgfplotstableread[col sep=comma,row sep=crcr]{
benchmark,h200,rtx6000\\
N-Queens,864.209,265.460\\
SpGEMM,9.532,7.39\\
MST,324.593,187.038\\
SSSP,12.415,10.066\\
PageRank,80.825,84.42\\
TriangleCounting,2293.990,2864.450\\
PrimeSieve,88.759,58.029\\
Karatsuba,273.861,140.484\\
RadixTree,1460.680,307.051\\
SmithWaterman,632.442,595.167\\
Fibonacci,5.073,6.624\\
Miniweather,1568.010,6914.879\\
}\tblsota

\pgfplotstableread[col sep=comma,row sep=crcr]{
benchmark,h200,rtx6000\\
N-Queens,24.010,13.881\\
SpGEMM,9.016,4.718\\
MST,69.779,29.294\\
SSSP,29.137,25.124\\
PageRank,106.969,48.56\\
TriangleCounting,133.839,104.641\\
PrimeSieve,10.854,7.899\\
Karatsuba,6221.420,2301.998\\
RadixTree,229.770,14.728\\
SmithWaterman,68.313,36.187\\
Fibonacci,1130.846,2025.524\\
Miniweather,1569.370,6757.700\\
}\tblstf

\pgfplotstableread[col sep=comma,row sep=crcr]{
benchmark,h200,rtx6000\\
N-Queens,19.333,4.728\\
SpGEMM,6.473,5.65\\
MST,77.215,32.074\\
SSSP,30.105,24.242\\
PageRank,83.485,51.95\\
TriangleCounting,93.339,82.137\\
PrimeSieve,10.906,8.479\\
Karatsuba,106985.000,4065.434\\
RadixTree,209.566,12.505\\
SmithWaterman,206.256,112.292\\
Fibonacci,10174.700,13379.283\\
Miniweather,2344.530,7326.632\\
}\tbliris

\pgfplotstableread[col sep=comma,row sep=crcr]{
benchmark,h200,rtx6000\\
N-Queens,33.881,5.851\\
SpGEMM,52.479,4.962\\
MST,58.294,33.666\\
SSSP,28.360,25.886\\
PageRank,21.4,24.48\\
TriangleCounting,536.354,491.447\\
PrimeSieve,305.235,148.448\\
Karatsuba,1614.760,70.617\\
RadixTree,112.740,13.743\\
SmithWaterman,67.926,31.744\\
Fibonacci,801.029,629.137\\
Miniweather,1405.690,6894.610\\
}\tblkokkos

\pgfplotstableread[col sep=comma,row sep=crcr]{
benchmark,h200,rtx6000\\
N-Queens,415.496,5.392\\
SpGEMM,41.918,5.104\\
MST,387.593,31.424\\
SSSP,169.601,24.368\\
PageRank,175.120,52.43\\
TriangleCounting,238.290,81.721\\
PrimeSieve,471.607,100.707\\
Karatsuba,2762.430,27.254\\
RadixTree,1618.480,14.692\\
SmithWaterman,3750.530,64.096\\
Fibonacci,4209.610,4295.047\\
Miniweather,2039.110,7005.003\\
}\tbllegion

\pgfplotstableread[col sep=comma,row sep=crcr]{
benchmark,h200,rtx6000\\
N-Queens,51.010,18.544\\
SpGEMM,6.984,4.753\\
MST,67.644,29.626\\
SSSP,29.255,23.498\\
PageRank,80.257,48.46\\
TriangleCounting,94.701,82.199\\
PrimeSieve,10.963,8.297\\
Karatsuba,5885.340,251.302\\
RadixTree,221.612,14.601\\
SmithWaterman,78.349,33.471\\
Fibonacci,1190.600,1105.618\\
Miniweather,1575.200,6774.011\\
 ,,\\
}\tbltaskflow

\pgfplotstableread[col sep=comma,row sep=crcr]{
benchmark,h200,rtx6000\\
N-Queens,50.7885,25.624\\
SpGEMM,6.29872,12.509\\
MST,138.132,36.104\\
SSSP,28.9342,24.564\\
PageRank,391.629,50.28\\
TriangleCounting,94.581,82.900\\
PrimeSieve,34.4039,10.142\\
Karatsuba,798.873,35.900\\
RadixTree,107.754,17.903\\
SmithWaterman,62.8606,32.579\\
Fibonacci,,\\
Miniweather,1546.750,6759.659\\
}\tblmustard

\pgfplotstableread[col sep=comma,row sep=crcr]{
benchmark,h200,rtx6000\\
N-Queens,8.92924,6.000\\
SpGEMM,60.0948,4.85\\
MST,257.856,30.917\\
SSSP,125.24,24.915\\
PageRank,105.159,26.33\\
TriangleCounting,189.286,81.917\\
PrimeSieve,595.334,255.119\\
Karatsuba,1539.060,63.047\\
RadixTree,169.707,14.407\\
SmithWaterman,93.6051,53.334\\
Fibonacci,2212.020,3247.864\\
Miniweather,1646.030,6921.355\\
}\tblstarpu

\newcommand{\gpucol}{h200}

\newcommand{\setrow}[1]{%
  \xdef\rowidx{-1}%
  \pgfplotstableforeachcolumnelement{benchmark}\of\tblandes\as\cb{%
    \ifnum\pdfstrcmp{\cb}{#1}=0 \xdef\rowidx{\pgfplotstablerow}\fi
  }%
}

\newcommand{\onebar}[2]{%
  \pgfplotstablegetelem{\rowidx}{\gpucol}\of#2
  \edef\thisval{\pgfplotsretval}%
  \ifx\thisval\empty\else
    \addplot[#1] coordinates {(bench,\thisval)};%
  \fi
}

\newcommand{\allbars}{%
  \onebar{andesStyle}{\tblandes}%
  \onebar{cudaStyle}{\tblsota}%
  \onebar{cudaSTFStyle}{\tblstf}%
  \onebar{irisStyle}{\tbliris}%
  \onebar{kokkosStyle}{\tblkokkos}%
  \onebar{legionStyle}{\tbllegion}%
  \onebar{taskflowStyle}{\tbltaskflow}%
  \onebar{mustardStyle}{\tblmustard}%
  \onebar{starpuStyle}{\tblstarpu}%
}

\newcommand{\benchpanel}[3][]{%
  \setrow{#2}%
  \nextgroupplot[title={#3},#1]%
  \allbars
}

\newcommand{\benchpanellegend}[2]{%
  \setrow{#1}%
  \nextgroupplot[title={#2}, legend to name=resultLegend, legend columns=-1,
    legend style={draw=none, font=\small,
      /tikz/every even column/.append style={column sep=0.2cm}}]%
  \onebar{andesStyle}{\tblandes}\addlegendentry{\sysname}%
  \onebar{cudaStyle}{\tblsota}\addlegendentry{Reference}%
  \onebar{cudaSTFStyle}{\tblstf}\addlegendentry{\stf}%
  \onebar{irisStyle}{\tbliris}\addlegendentry{IRIS}%
  \onebar{kokkosStyle}{\tblkokkos}\addlegendentry{Kokkos}%
  \onebar{legionStyle}{\tbllegion}\addlegendentry{Legion}%
  \onebar{taskflowStyle}{\tbltaskflow}\addlegendentry{TaskFlow}%
  \onebar{mustardStyle}{\tblmustard}\addlegendentry{Mustard}%
  \onebar{starpuStyle}{\tblstarpu}\addlegendentry{StarPU}%
}

\begin{abstract}

High-performance computing (HPC) workloads such as graph traversal,
combinatorial search, and state-space exploration generate parallel work whose
size and structure emerge during execution. Scheduling such workloads
efficiently on GPUs is challenging due to the overhead of coordinating
dynamically generated work. 
Host-driven execution can incur synchronization latency when subsequent work depends on GPU results, and persistent GPU schedulers avoid host round trips at the cost of extra instructions, memory bandwidth, and register usage.


We present \sysname, a GPU task runtime that combines dynamic work generation
with bulk-synchronous execution. \sysname organizes dynamically created tasks
into device-launched phases, using kernel boundaries to order dependent
computations. Grouping work into phases amortizes scheduling overhead and
permits specialized kernel launches.
Programmers express parallel computations through \textit{Flows}, a structured
interface whose operators specify transformations, parallel loops, recursion,
and reductions. The operators expose computation structure and dependencies,
enabling the runtime to fuse adjacent operations, specialize task execution,
and generate hierarchical reductions.

On an NVIDIA RTX PRO 6000 Blackwell GPU, \sysname achieves a $4.0\times$
speedup on single-source shortest paths over the fastest competing tasking
framework, while delivering comparable or better performance across twelve
benchmarks. 
A GPU port
of the Rumur model-checking backend using \sysname achieves $6.4$--$24.3\times$
higher state-exploration throughput than GPUExplore 3.0, a state-of-the-art GPU
model checker.
\sysname demonstrates that GPUs can efficiently generate, schedule, and execute
dynamic work without repeated host scheduling, from individual algorithms to a
complete model-checking application.
\end{abstract}

\maketitle

\section{Introduction}
\label{sec:intro}

High-performance computing (HPC) workloads such as graph traversal and
combinatorial search discover new work as computation progresses. For example,
a frontier-based graph traversal processes a set of active vertices, called a
\emph{frontier}, and constructs the next frontier from the neighbors it
discovers~\cite{Wang2016}. Similar behavior arises in model checking, which
explores reachable system states to verify properties of concurrent
protocols~\cite{Baier2008,Holzmann1997,murphi,Stern1997,Wijs2014}. Processing a
state discovers successor states that require further examination. In both
examples, the amount of work and the number of processing rounds depend on
the input.

Processing different frontier vertices or system states in parallel makes GPUs
an attractive target for acceleration. Though, efficient execution must
accommodate newly discovered work and its dependencies while maintaining sufficient parallelism
to use the GPU effectively. The execution
strategy must therefore manage changing work sets without making their
coordination the bottleneck.

Task-based programming lets an application express newly discovered work while
delegating scheduling to a \emph{runtime}. In graph traversal, for example,
processing a vertex can be expressed as a \emph{task}: a computation together
with its arguments and dependencies. The runtime schedules the task once the
computations it depends on have completed.
During execution, a task can discover additional vertices and create tasks to
process them, enabling \emph{dynamic task generation}.
The application specifies what work becomes available and the runtime
determines how to execute it on the GPU.

The task abstraction gives the runtime flexibility to choose the granularity of
GPU execution. The runtime can group several tasks into one GPU
kernel\footnote{A GPU \emph{kernel} is a function launched over GPU threads,
and its boundary need not coincide with a logical task boundary.} or use
several kernels to implement a larger computation. Performance consequently
depends on how the runtime maps ready tasks to kernels and coordinates their
execution.

Host-driven runtimes, in which the CPU (host) enqueues kernels, incur
coordination costs when the host must inspect GPU-computed results to determine
subsequent work.
However, a host-driven graph traversal may need to retrieve a frontier's size
or a termination condition before choosing the next launch. CUDA graphs reduce
submission overhead by representing GPU operations and their dependencies for
execution together. Additionally, device-side launches and conditional nodes
also support control flow over predefined graph bodies~\cite{NVIDIACUDAGraphs}.
For evolving work, however, that is not handled by the predefined execution
structure, the application or runtime must manage new tasks explicitly,
potentially exposing host-device coordination.

Persistent GPU scheduling avoids host round trips by keeping task management
on the device, but that management competes with application work for GPU
resources. Prior systems already support dynamic task creation on the
GPU~\cite{Steinberger2014,Belviranli2018} via the use of a \emph{persistent kernel}. A persistent kernel is a
long-running kernel with no set duration. In this kernel, workers repeatedly obtain and execute tasks, only ending the kernel once all work is completed. Queue management, dependency tracking, and worker coordination add
instructions and memory accesses, while scheduler state occupies registers.
When different task types share a kernel, they also share its resource
constraints~\cite{NVIDIACUDAKernelResources}. The challenge is to retain dynamic task generation without
spending excessive GPU resources coordinating individual tasks.

\para{This paper}
We present \sysname, a GPU-native task runtime that groups dynamically
generated work into bulk-synchronous phases to amortize scheduling overhead.
\emph{Bulk-synchronous parallel (BSP) execution} organizes work into phases
separated by synchronization boundaries~\cite{Valiant1990}. Tasks generate
subsequent work on the GPU, and ordered kernel boundaries make completed
results available to dependent computations in later
phases. The \emph{executor}, the runtime
component that dispatches tasks, groups ready work by its required parallelism
and launches the corresponding kernels from the device.

Grouping ready tasks into phases lets many GPU threads perform application
work while sharing the cost of scheduling and kernel launches. Separate
launches also permit \emph{kernel specialization}, which generates kernels
tailored to particular task computations, without carrying a persistent
scheduling loop through every computation. The benefit depends on having
enough parallel work to amortize phase transitions. Each transition incurs
launch overhead, and each phase waits for its slowest task before subsequent
work can begin. As a result, BSP can sometimes trade latency or GPU utilization
for lower scheduling overhead.

Controlled experiments quantify the scheduling and register costs of BSP.
In a synthetic task tree with near-empty task bodies where each internal task
creates eight children, queued BSP execution achieves $1.2$--$8.3\times$ higher
scheduling throughput than our persistent work-stealing scheduler with virtual
task dispatch (\Cref{sec:eval:bsp}). Its idle workers obtain tasks from other
workers' queues. With a task body holding 32 values in registers, BSP uses
48 registers per thread versus 222 for work stealing, permitting 40 versus
8 resident \emph{warps}, groups of 32 GPU threads, per multiprocessor.
BSP runs $3.92\times$ faster on the 19-million-task tree
(\Cref{tab:bsp_regs_mem}). These results demonstrate the combined benefits of
phase-based execution and specialized task kernels in the tested configurations.

\para{Programming insight}
Phase-based scheduling reduces coordination overhead, but efficient task
execution also requires computation structure beyond task dependencies.
Dependencies specify execution order; optimizing task bodies also requires
knowing which operations are independent and where synchronization is needed.
\sysname obtains this information through \emph{Flows}. A \emph{Flow} composes
operations on data using operators for transformations, parallel loops,
recursion, and reductions that combine multiple results into one value. These
operators expose independence and synchronization boundaries, while typed user
functions expose computations for kernel specialization.

A transformation pipeline followed by a reduction illustrates how that
structure enables optimization. For per-item transformations with compatible
thread configurations and no intervening synchronization boundary,
\emph{task fusion} combines adjacent operations into one task, eliminating
intermediate scheduling and launches. Specialization lets the compiler optimize
the combined computation. The reduction operator enables \emph{hierarchical
reduction}: combining partial results within thread groups before updating a
shared result. Boundaries around recursive task generation constrain fusion,
and task bodies can still use GPU-specific cooperation and synchronization.

Delegating scheduling and these optimizations also reduces explicit application
orchestration. Across our benchmark implementations, \sysname has
the lowest aggregate cognitive-complexity score~\cite{Campbell2018}, a measure
of control-flow structure in the framework-specific code
(\Cref{sec:eval:complexity}).

\definecolor{mcbar}{HTML}{6F8F7E}
\begin{figure}[t]
  \centering
  \begin{tikzpicture}
    \begin{axis}[
      ybar,
      width=\columnwidth,
      height=3.8cm,
      bar width=17pt,
      xmin=0.4, xmax=5.6,
      ymin=1, ymax=29,
      xtick={1,2,3,4,5},
      xticklabels={Peterson,{Dining\\Philosophers},{MESI\\$N=24$},Anderson,MCS},
      ytick={1,10,20},
      ylabel={Relative throughput ($\times$)},
      tick label style={font=\footnotesize},
      xticklabel style={font=\scriptsize,align=center},
      label style={font=\footnotesize},
      axis x line*=bottom,
      axis y line*=left,
      xtick style={draw=none},
      ymajorgrids=true,
      grid style={gray!20},
      point meta=y,
      nodes near coords={\pgfmathprintnumber[fixed,precision=1]{\pgfplotspointmeta}$\times$},
      every node near coord/.append style={font=\footnotesize,anchor=south},
      clip=true,
    ]
      \addplot[fill=mcbar,draw=none] coordinates {
        (1,{791.5/106.0})
        (2,{528.9/21.8})
        (3,{184.4/8.7})
        (4,{627.8/98.8})
        (5,{877.6/118.6})
      };
    \end{axis}
  \end{tikzpicture}
  \caption{\sysname-Rumur exploration throughput relative to GPUExplore 3.0
  across five protocols. Higher is better.}
  \label{fig:intro_model_checking}
\end{figure}
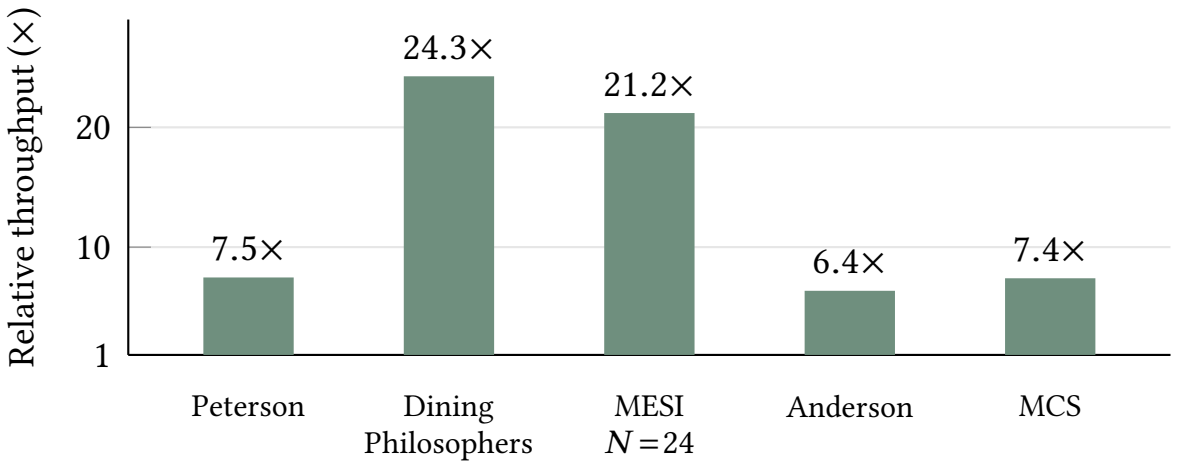

\para{Evaluation}
We compare \sysname with seven GPU tasking systems to evaluate dynamic tasking
against alternative execution and programming models on one GPU.
\stf~\cite{Augonnet2024}, Taskflow~\cite{Huang2022}, and
Mustard~\cite{Turimbetov2025} provide the closest comparisons with stream- and
graph-based task execution, including device-side orchestration in Mustard.
StarPU~\cite{Augonnet2010}, Legion~\cite{Bauer2012}, and IRIS~\cite{Kim2021}
test the overhead of broader heterogeneous runtimes in the same single-GPU
setting. Kokkos~\cite{Edwards2014} tests competitiveness with a
performance-portable programming model. The controlled scheduler experiment
separately examines BSP's scheduling and resource costs.

Across twelve benchmarks on an NVIDIA RTX PRO 6000 Blackwell GPU, \sysname
achieves a $4.0\times$ speedup on single-source shortest paths over the fastest
competing framework and comparable or better performance across the rest. We
include additional graph inputs and search sizes to test the consistency of
those gains. Ablations further quantify the contributions and trade-offs of
fusion, specialization, and hierarchical reductions (\Cref{sec:eval}).

\para{Application significance}
Model checking tests dynamic tasking in a complete application while addressing
the correctness of cache-coherence and mutual-exclusion
protocols~\cite{Baier2008,Holzmann1997,murphi}. Exploring reachable states
generates further work and requires detecting previously visited states,
exercising dynamic task creation and irregular memory access. We port the
Rumur~\cite{Rumur} backend to generate Flows for GPU execution. Across five
protocols, the port achieves $6.4$--$24.3\times$ higher exploration throughput
than the state-of-the-art specialized GPU model checker GPUExplore
3.0~\cite{Wijs2023} (\Cref{fig:intro_model_checking}). Both systems explore the
same state spaces, with optimizations that prune equivalent states or execution
orders disabled.

\para{Contributions}
The paper makes three contributions:
\begin{enumerate}[leftmargin=*]
    \item A GPU-resident executor that organizes dynamically generated tasks
      into bulk-synchronous phases, with task queues and device-side memory
      management supporting execution across different degrees of parallelism
      (\Cref{sec:design,sec:executor}).
    \item The Flow programming interface and its integration with task fusion,
      kernel specialization, and reductions
      (\Cref{sec:api}).
    \item An evaluation of the design's benefits and limitations using
      scheduling experiments, ablations, twelve benchmarks, and a complete
      GPU model-checking application
      (\Cref{sec:eval}).
\end{enumerate}

\section{Background and prior work}
\label{sec:related}

GPU task runtimes differ in where scheduling decisions occur, how dependencies
are expressed, and how logical tasks map to kernels. Here, we review the execution
mechanisms and prior approaches that motivate \sysname's design.

\subsection{GPU execution mechanisms}
\label{sec:related:execution}

Kernel resource requirements constrain how much work can execute concurrently.
A GPU kernel launches a grid of thread blocks onto streaming multiprocessors
(SMs). Registers and shared memory are finite resources on each SM, so a
kernel's requirements can limit the number of resident blocks. Scheduling code
executed within a kernel shares those resources with application
code~\cite{NVIDIACUDAKernelResources}.

CUDA can order dependent kernels without requiring the host to wait after each
launch. A \emph{stream}~\cite{NVIDIACUDAStreams} is an ordered sequence of
operations, which the CPU can enqueue asynchronously, and events can establish
dependencies between streams. The host needs to wait for results when it must
inspect them to decide what work to submit next. CUDA Dynamic Parallelism also
allows GPU threads to launch kernels, with tail launches providing an ordering
mechanism for subsequent work after preceding GPU work
completes~\cite{NVIDIACUDADynamicParallelism}. Device-side scheduling can
therefore use separate kernels as well as persistent workers.

\subsection{Host and graph-based execution}
\label{sec:related:host}

Task-based interfaces separate application dependencies from scheduling policy.
CPU-based systems such as Cilk~\cite{Blumofe1995}, OpenCilk~\cite{Schardl2023},
and ParlayLib~\cite{Blelloch2020} provide this separation for fork--join and
parallel algorithms. Heterogeneous runtimes, including
StarPU~\cite{Augonnet2010}, Legion~\cite{Bauer2012}, and IRIS~\cite{Kim2021},
extend runtime management to computations and data distributed across CPUs and
accelerators. Their scope includes placement and data movement across devices,
beyond scheduling work within one GPU.

GPU programming frameworks expose different levels of computation structure.
Taskflow~\cite{Huang2022} provides heterogeneous task graphs, including GPU
execution through CUDA graphs. \stf~\cite{Augonnet2024} derives dependencies
from declared data accesses and supports stream and graph execution backends.
Kokkos~\cite{Edwards2014} instead emphasizes performance portability through
data-parallel operations and memory abstractions. These interfaces provide
useful comparisons without requiring identical scheduling mechanisms.

CUDA graphs reduce repeated submission overhead while supporting device-side
control decisions. Conditional nodes permit branching and looping over
predefined graph bodies, and device graph launches allow GPU code to select
subsequent graph execution~\cite{NVIDIACUDAGraphs}.
Mustard~\cite{Turimbetov2025} uses CUDA graphs to execute a host-initialized
task graph across GPUs, with device-side dependency tracking and load
balancing. However, predefined graph structure does not preclude discovering
work inside kernels. Representing and scheduling newly created application
tasks still requires an appropriate mechanism within or beyond those graph
bodies.

\subsection{GPU-resident task scheduling}
\label{sec:related:resident}

Device-side task queues provide another way to schedule work as it is discovered
within running kernels without host involvement.
Tzeng et al.~\cite{Tzeng2010} study GPU task queues with stealing and donation
for irregular workloads. Whippletree~\cite{Steinberger2014} supports dynamic
task creation and execution at different levels of the GPU thread hierarchy.
Juggler~\cite{Belviranli2018} executes dependent OpenMP tasks through an
in-device runtime, avoiding host involvement and kernel-wide barriers during
execution. These systems establish GPU task scheduling as an alternative to
repeated host orchestration.

A common execution strategy in these systems is persistent scheduling:
workers in a long-running kernel repeatedly obtain and execute tasks.
The workers can start newly eligible tasks without a new kernel launch or
a global phase boundary, but queue operations and dependency tracking consume
instructions and memory accesses. Scheduler state also contributes to kernel
resource requirements. The relative costs depend on task granularity,
available parallelism, and the computations sharing the kernel.

\sysname explores a different trade-off between coordination and execution. It
combines dynamic task generation with bulk-syn\-chronous phases and uses Flow
operations to expose opportunities for optimizations.
The following sections explain the execution model, its runtime mechanisms, and
the programming interface that enables those optimizations.

\section{Andes overview and execution model}\label{sec:design}

The main design goal in \sysname is to separate the discovery of application
work from its organization into GPU execution phases. We now introduce the
\sysname system components, explain how dynamically generated tasks progress
through phases, and identify the benefits of the execution model.

\subsection{System overview}
\label{sec:design:overview}

\sysname combines a programming interface (\emph{Flows}) that describes
computation with an executor that manages its execution. Flows expresses
operations and their dependencies, exposing computation structure that enables
the optimizations (\Cref{sec:api}). The GPU-resident executor manages task
instances, groups ready work, and dispatches kernels. The host prepares
application data and submits the initial computation, and device code generates
and schedules subsequent work until the computation completes.

In Karatsuba multiplication, for example, the executor must manage newly
generated tasks and the computations waiting for their results
(\Cref{fig:graph_vs_bsp}). Splitting the operands creates three subproducts:
$z_0$ and $z_2$ multiply the low and high halves,
respectively, while $z_1$ multiplies sums of those halves. Each subproduct may
recursively create further work. A combine operation consumes the three
results once they are available. \sysname manages these task instances and
dependencies as they arise, allowing the amount and structure of the work to
be determined during execution.

\subsection{Phase-based execution and ordering}
\label{sec:design:phases}

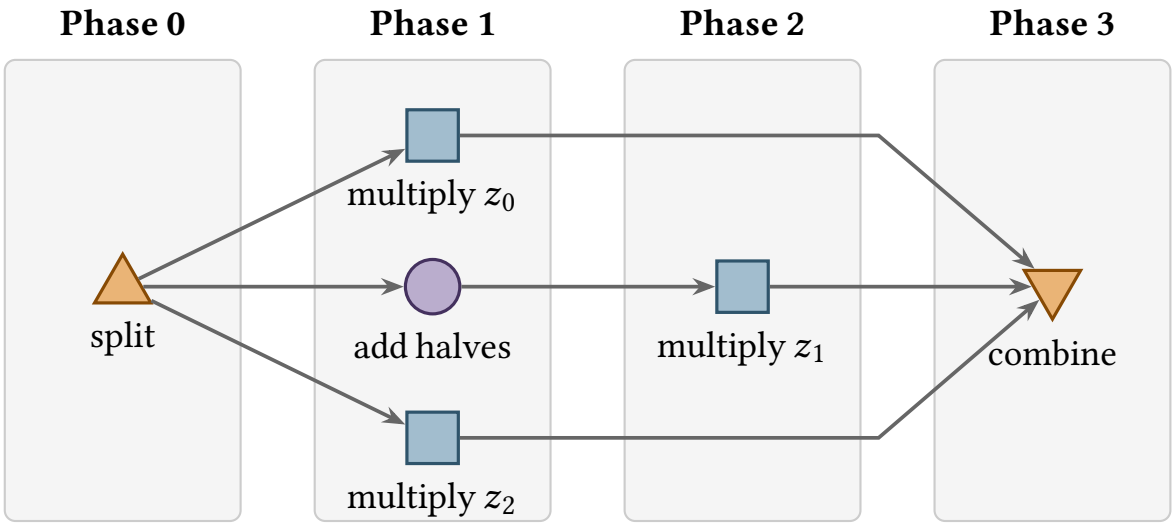
\begin{figure}[t]
\centering
\begin{tikzpicture}[
  font=\footnotesize,
  tSplit/.style={taskSplit,minimum size=0.43cm},
  tCombine/.style={taskCombine,minimum size=0.43cm},
  tMul/.style={taskMul,minimum size=0.34cm},
  tAdd/.style={taskAdd,minimum size=0.36cm},
  dep/.style={-{Stealth[length=1.5mm]},line width=0.7pt,black!60},
  tasklabel/.style={font=\footnotesize,below=3pt,inner sep=0pt},
]
\foreach \phase/\xx in {0/0,1/2.05,2/4.10,3/6.15}{
  \filldraw[fill=black!4,draw=black!20,rounded corners=2pt,line width=0.4pt]
    (\xx-0.78,-1.55) rectangle (\xx+0.78,1.50);
  \node[font=\footnotesize\bfseries,anchor=south] at (\xx,1.55) {Phase \phase};
}
\node[tSplit,label={[tasklabel]below:split}] (split) at (0,0) {};
\node[tMul,label={[tasklabel]below:multiply $z_0$}] (z0) at (2.05,1.0) {};
\node[tAdd,label={[tasklabel]below:add halves}] (add) at (2.05,0) {};
\node[tMul,label={[tasklabel]below:multiply $z_2$}] (z2) at (2.05,-1.0) {};
\node[tMul,label={[tasklabel]below:multiply $z_1$}] (z1) at (4.10,0) {};
\node[tCombine,label={[tasklabel]below:combine}] (combine) at (6.15,0) {};
\foreach \dest in {z0,add,z2}{\draw[dep] (split) -- (\dest);}
\draw[dep] (add) -- (z1);
\draw[dep] (z1) -- (combine);
\draw[dep] (z0.east) -- (5.0,1.0) -- (combine.north west);
\draw[dep] (z2.east) -- (5.0,-1.0) -- (combine.south west);
\end{tikzpicture}
\caption{Karatsuba dependencies grouped into phases before fusion.
Multiplications are leaf tasks; shaded bands denote phases, each of which
may use multiple kernels.}
\Description{A dependency graph grouped into four phases: split, two products
and addition of operand halves, the product of those sums, and combination of
all three products. Phase bands do not represent individual kernel launches.}
\label{fig:graph_vs_bsp}
\end{figure}

A phase groups ready tasks for execution on the GPU. At phase transitions, the
executor can schedule newly generated work whose dependencies are satisfied,
and tasks with unresolved dependencies remain deferred. Phases are therefore
formed incrementally from the work discovered during execution.
\Cref{fig:graph_vs_bsp} illustrates a phase assignment for one Karatsuba level
with leaf multiplications. After splitting, two products and the addition can
execute in the same phase. The third product follows the addition, and
combination waits for all three products. Fusion optimization can further
change the task grouping, as discussed in \Cref{sec:api}.

Logical tasks and kernel launches serve different purposes in \sysname. A task
describes application work and its dependencies, whereas a kernel determines
how GPU threads execute that work. Compatible tasks can share a kernel launch,
while a phase can use several launches for different task groups. The executor
can also dedicate a specialized kernel to a task with enough internal
parallelism. \Cref{sec:executor} describes how task requirements determine
grouping and dispatch.

Ordered phase transitions make completed results available to dependent work.
The device-side controller uses CUDA Dynamic Parallelism tail launches to
advance execution after the preceding task kernels complete. The launch
ordering and memory-consistency guarantees make their global-memory results
visible to dependent computations in subsequent
phases~\cite{NVIDIACUDADynamicParallelism}. The runtime enforces dependencies
expressed through its interface.
Within a phase, task bodies remain responsible for synchronizing cooperating
threads and concurrent accesses to shared application data.

\subsection{Benefits and trade-offs}
\label{sec:design:tradeoffs}

Grouping ready work amortizes scheduling and launch costs across tasks.
Separate launches also permit kernel configurations and code specialized for
the computation being executed. Furthermore, generic dispatch and specialized
kernels are complementary execution options. For example, task code can be specialized
at compile time while task instances and dependencies are discovered during
execution. Flows provides the computation structure needed to apply fusion,
specialization, and hierarchical reductions, whose effects are evaluated in
\Cref{sec:eval:ablation}.

The benefit of phase-based execution depends on the parallel work available
within each phase. Launch overhead is harder to amortize when phases contain
little work, and a phase must wait for its slowest task before subsequent
phases can begin. Dependent work may consequently wait even after its own
predecessors finish, increasing latency or leaving GPU resources idle.
\Cref{sec:eval:bsp} examines how task-tree structure affects the amortization of
launch and scheduling costs. 

\section{Executor design}\label{sec:executor}

The executor organizes dynamically generated tasks into phases launched on the
GPU. It groups tasks based on their required parallelism, separates current execution
from subsequent task insertion, and manages dependencies and memory across
phase boundaries. These mechanisms implement the execution model introduced in
\Cref{sec:design}.

\subsection{Task representation and grouping}
\label{sec:executor:grouping}

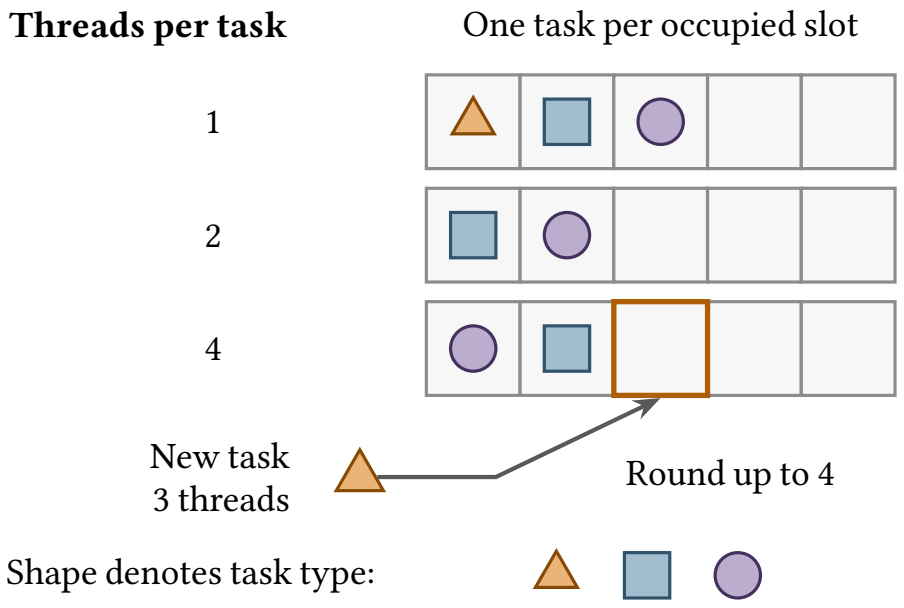
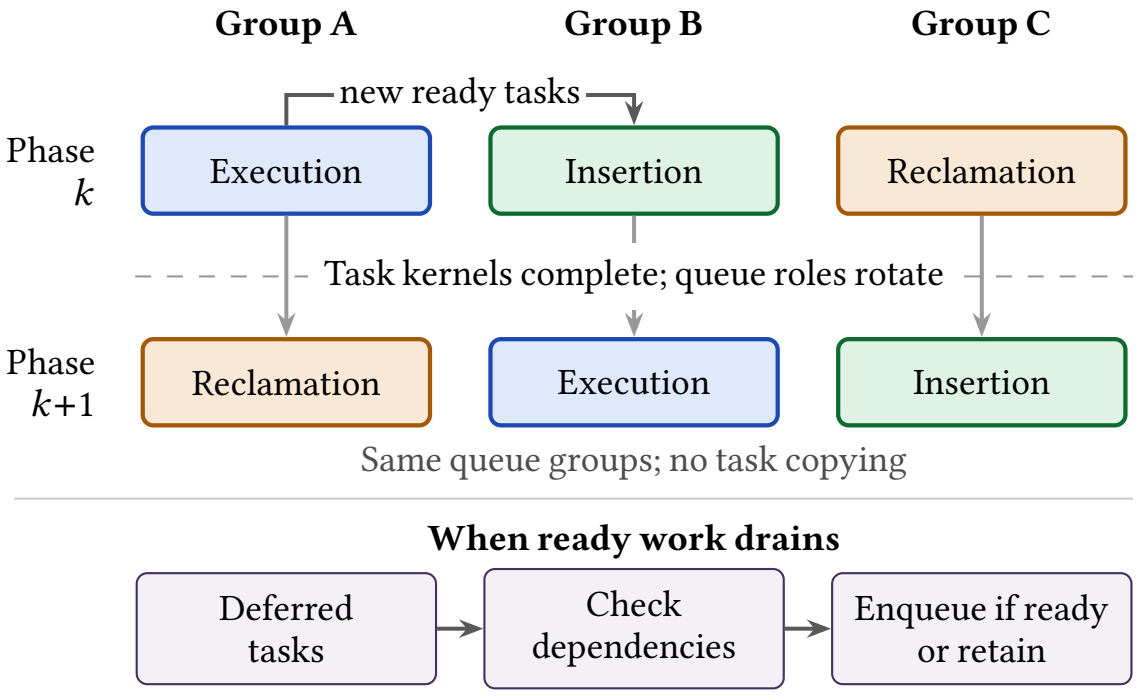
\begin{figure*}[t]
\centering
\begin{subfigure}[b]{0.48\textwidth}
\centering
\begin{tikzpicture}[
  font=\footnotesize,
  cell/.style={draw=black!45, line width=0.6pt, minimum size=0.62cm,
               inner sep=0pt, fill=black!3},
  flow/.style={-{Stealth[length=1.8mm]}, line width=0.8pt, black!65},
]
\node[font=\footnotesize\bfseries,align=center] at (1.05,0.62)
  {Threads per task};
\node[align=center] at (4.44,0.62) {One task per occupied slot};
\foreach \y/\threads in {0/1,-0.75/2,-1.5/4}{
  \node[anchor=east] at (1.65,\y) {\threads};
  \foreach \i in {0,...,4}{
    \node[cell] at ({3.2+0.62*\i},\y) {};
  }
}
\node[taskSplit,minimum size=0.32cm] at (3.2,0) {};
\node[taskMul,minimum size=0.30cm] at (3.82,0) {};
\node[taskAdd,minimum size=0.30cm] at (4.44,0) {};
\node[taskMul,minimum size=0.30cm] at (3.2,-0.75) {};
\node[taskAdd,minimum size=0.30cm] at (3.82,-0.75) {};
\node[taskAdd,minimum size=0.30cm] at (3.2,-1.5) {};
\node[taskMul,minimum size=0.30cm] at (3.82,-1.5) {};
\node[cell,draw=recC!80!black,line width=1pt] (target) at (4.44,-1.5) {};
\node[taskSplit,minimum size=0.36cm] (incoming) at (2.45,-2.35) {};
\node[anchor=east,align=right] at (2.1,-2.35) {New task\\3 threads};
\draw[flow] (incoming.east) -- (3.35,-2.35) -- (target.south);
\node[anchor=west] at (4.1,-2.35) {Round up to 4};
\node[anchor=west] at (0,-3.0) {Shape denotes task type:};
\node[taskSplit,minimum size=0.32cm] at (3.75,-3.0) {};
\node[taskMul,minimum size=0.30cm] at (4.35,-3.0) {};
\node[taskAdd,minimum size=0.30cm] at (4.95,-3.0) {};
\end{tikzpicture}
\caption{Tasks grouped by required parallelism.}
\label{fig:task_enqueue}
\end{subfigure}\hfill
\begin{subfigure}[b]{0.48\textwidth}
\centering
\begin{tikzpicture}[
  font=\footnotesize,
  mq/.style={draw,rounded corners=2pt,minimum width=1.9cm,
             minimum height=0.57cm,inner sep=3pt,line width=0.8pt},
  exe/.style={mq,fill=exeC!14,draw=exeC!75!black},
  ins/.style={mq,fill=insC!14,draw=insC!65!black},
  rec/.style={mq,fill=recC!17,draw=recC!75!black},
  flow/.style={-{Stealth[length=1.6mm]},line width=0.75pt,black!65},
  deferredstep/.style={draw=defC!65!black,fill=defC!8,rounded corners=2pt,
               minimum height=0.7cm,minimum width=1.98cm,inner sep=4pt,align=center},
]
\foreach \x/\name in {1.8/A,4.1/B,6.4/C}{
  \node[font=\footnotesize\bfseries] at (\x,0.95) {Group \name};
}
\node[anchor=east,align=right] at (0.65,0) {Phase\\$k$};
\node[exe] (a1) at (1.8,0) {Execution};
\node[ins] (b1) at (4.1,0) {Insertion};
\node[rec] (c1) at (6.4,0) {Reclamation};
\draw[flow] (a1.north) -- (1.8,0.5) -- (4.1,0.5) -- (b1.north);
\node[fill=white,inner sep=1pt] at (2.95,0.5) {new ready tasks};

\node[anchor=east,align=right] at (0.65,-1.4) {Phase\\$k{+}1$};
\node[rec] (a2) at (1.8,-1.4) {Reclamation};
\node[exe] (b2) at (4.1,-1.4) {Execution};
\node[ins] (c2) at (6.4,-1.4) {Insertion};
\foreach \before/\after in {a1/a2,b1/b2,c1/c2}{
  \draw[flow,black!40] (\before.south) -- (\after.north);
}
\draw[dashed,black!40] (0.8,-0.7) -- (7.4,-0.7);
\node[fill=white,inner sep=3pt,align=center] at (4.1,-0.7)
  {Task kernels complete; queue roles rotate};
\node[text=black!70] at (4.1,-1.93) {Same queue groups; no task copying};

\draw[black!20] (0,-2.17) -- (7.4,-2.17);
\node[font=\footnotesize\bfseries] at (4.1,-2.45) {When ready work drains};
\node[deferredstep] (deferred) at (1.8,-3.03) {Deferred\\tasks};
\node[deferredstep] (check) at (4.1,-3.03) {Check\\dependencies};
\node[deferredstep] (outcome) at (6.4,-3.03)
  {Enqueue if ready\\or retain};
\draw[flow] (deferred.east) -- (check.west);
\draw[flow] (check.east) -- (outcome.west);
\end{tikzpicture}
\caption{Queue roles and deferred-task processing.}
\label{fig:andes_struct}
\end{subfigure}
\caption{Executor task management. Each queue entry represents one task.
Queue groups rotate roles after task kernels complete; deferred tasks are
checked when ready work drains.}
\Description{Left: tasks are grouped into queues for one, two, or four threads;
shapes denote task types, and a three-thread task enters the four-thread queue.
Right: across successive phases, group A changes from execution to reclamation,
B from insertion to execution, and C from reclamation to insertion without
copying tasks. A separate dependency check enqueues ready deferred tasks and
retains unresolved tasks when ready work drains.}
\label{fig:executor_overview}
\end{figure*}

The executor groups ready tasks by their thread requirements to determine how
much parallel work to launch. A task object records its computation,
arguments, and required thread count; a queue entry stores a pointer to that
object. Queues are organized into \emph{size classes}, with thread requirements
rounded up to a power of two. For example, a task requiring three threads
enters the four-thread queue (\Cref{fig:task_enqueue}). Each task occupies one
queue entry regardless of its thread requirement, so expressing a large
parallel computation does not require enqueuing an object for every thread.

Grouping by thread count determines the mapping of work to GPU threads, while
task type determines the computation those threads execute. Different task
types can share a size class. The generic execution kernel maps threads to
queue entries and invokes each task through a common interface, selecting its
implementation at runtime (\emph{virtual dispatch}). For sufficiently large
tasks, the executor can instead launch a kernel specialized for the task's
computation. Flows supplies the typed computation needed for that
specialization (\Cref{sec:api}). Tasks in the same size class require similar
thread counts but may perform different computations.

\subsection{Device-side phase progression}
\label{sec:executor:phases}

Separate queue roles allow running tasks to generate subsequent work without
modifying the queues being consumed. To support these roles across task sizes,
the executor maintains three groups of size-class queues, called
\emph{multi-queues}: an \emph{execution} group containing current tasks, an
\emph{insertion} group collecting newly created ready tasks, and a
\emph{reclamation} group holding completed tasks for cleanup. Within a phase,
the device-side controller launches kernels for the nonempty execution queues,
while those tasks append new work to the insertion group. The reclamation group
releases task storage from an earlier phase. Hardware resources determine how
many of the dispatched tasks can execute concurrently.

Ordered phase transitions make newly inserted work available for execution. The
controller uses CUDA Dynamic Parallelism tail launches to continue after
preceding work completes, using the ordering guarantees described in
\Cref{sec:design:phases}.
The queue groups then rotate roles: insertion becomes execution, execution
becomes reclamation, and the reclaimed group becomes insertion
(\Cref{fig:andes_struct}). Rotation changes which group serves each role
without copying tasks between groups. Consumers therefore read a queue only
after its producers finish. Concurrent producers still use atomics to reserve
insertion positions and coordinate queue growth. Phase separation removes the
need to consume entries while they are being published.

\subsection{Deferred tasks and dependency resolution}
\label{sec:executor:dependencies}

Tasks whose inputs are not yet available remain outside the executable queues.
A \emph{future} is a handle to a result together with the state needed to
determine whether that result is ready. Tasks with unresolved futures enter a
separate \emph{deferred queue}. In a reduction for example, the final result can only be written out
once all intermediate results are accumulated, so the task waits in the defered queue.

The executor revisits deferred tasks after the current executable work and its
newly generated ready descendants have drained. A parallel pass reads deferred
tasks from one internal queue and checks their dependencies. Ready tasks enter
the insertion multi-queue for subsequent execution phases, while unresolved
tasks move to a second queue. Swapping the two deferred queues after the pass
makes the retained tasks available for the next dependency check. Dependency
checks are thus batched rather than performed continuously, which can delay a
task even after its inputs become ready. The executor defers tasks only when phase order does not guarantee a task's inputs, such as when a Flow accumualtes results from nested subflows. When the order of phases ensures that inputs will be complete, tasks bypass the deferrred queue and avoid this delay. Normal completion requires the
executable and deferred work to finish and pending reclamation to complete.

\subsection{Allocation and safe reclamation}
\label{sec:executor:memory}

Queue storage must accommodate newly discovered work and become reusable as
tasks complete. To support changing queue sizes, the executor draws buffers
from a shared memory pool and adds them to individual size-class queues as
needed. Once a queue's tasks have finished, its storage can be reclaimed, but
cleanup must retain access to the entries identifying those tasks. The executor
therefore releases the completed task objects before resetting their queue
buffers for reuse.

Task completion does not necessarily end the lifetime of its results.
Deferred tasks remain allocated while waiting, and result storage must survive
until dependent computations consume it. The runtime manages these lifetimes
separately from the rotation of executable queues.
We use the Gallatin memory allocator~\cite{McCoy2024} to allocate task objects
and internal storage on the GPU. It
supports variable-sized allocations and coalesces same-sized allocation
requests within a warp, accommodating bursts of task creation without requiring
host allocation for each task.

The executor provides the scheduling and storage mechanisms for dynamic work.
The next section explains how Flows exposes computation structure so that
compatible operations can be fused and their execution specialized.

\section{Programming model}\label{sec:api}

Flows exposes the computation structure needed to optimize the tasks managed
by the executor. Programmers compose typed operations that express parallel
work, dependencies, and control flow. \sysname uses that structure to combine
compatible operations, specialize kernels, and organize reductions.

\subsection{Expressing computation with Flows}
\label{sec:api:composition}

A \emph{Flow} is a composition of operations whose outputs become inputs to
subsequent operations. Its operators describe how work is generated and how
results are consumed. For example, a \texttt{for\_each} operator specifies a
parallel iteration space, \texttt{transform} applies a function to each input,
and \texttt{reduce} combines parallel outputs into one result. A composition
of \texttt{for\_each}, two transformations, and a reduction therefore exposes
both per-item computation and the point where results must be combined.
Logical operators need not correspond individually to executor tasks or
kernel launches.

Typed user functions supply the computations within those operators. Each
function is a \emph{functor}, a callable object such as a C++ lambda, and
compile-time checks ensure that the outputs of one stage match the inputs of
the next. A runtime context, \texttt{Ctx}, gives the function access to its
logical task index, cooperative memory allocation, and task creation where
supported by the operator. Programmers can also specify GPU cooperation:
\texttt{block<B>()} assigns $B$ threads to cooperate on each logical item of
the preceding operation. Such functions remain responsible for synchronization
among cooperating threads and concurrent accesses to shared application data.
Flows delegates scheduling to the executor while retaining control over the
computation inside tasks.

\subsection{Dynamic work and dependencies}
\label{sec:api:dynamic}

A Flow's operator composition can be known at compile time while its task
population and execution length emerge at runtime. A \texttt{for\_each}
operation can determine its iteration space from input data, a
\texttt{recurse} operation can generate children, and \texttt{while\_loop}
can repeat a body according to GPU-computed results. These operators express
dynamic execution without requiring the host to construct every task instance.

Recursion creates new work while futures connect computations that depend on
its results. Within a \texttt{recurse} operation, a user function invokes
\texttt{Ctx::subtask()} to create child tasks. The Karatsuba example in
\Cref{sec:design:overview} illustrates the required relationship: recursive
subproducts generate further work, while combination waits for their results.
Futures express those dependencies, and the executor's deferred queues enforce
them (\Cref{sec:executor:dependencies}). Recursive expansion can span multiple
execution phases. The number of logical operators does not determine the number
of phases.

Iteration composes parallel work and result-dependent control within one Flow.
\Cref{fig:pagerank_code} illustrates PageRank: the loop body generates work for
each vertex, gathers neighboring ranks, and computes the updated rank and its
absolute change. A sum reduction produces the total rank change, and a final
transformation swaps the rank buffers. The loop repeats until the summed
change falls below $10^{-4}$, matching the evaluation criterion. The host
constructs the Flow and submits the initial state, including a convergence
value that starts the first iteration; subsequent convergence
checks and iterations execute on the GPU. The example demonstrates composition
and device-side control, while the optimization benefits are measured
separately in \Cref{sec:eval:flows}.

\begin{figure}[t]
\centering
\begin{minipage}{\columnwidth}
\small
\begin{verbatim}
// Functor bodies and graph arguments omitted.
auto body = flow(executor)
  .for_each(SpawnVertices{})
  .transform(GatherRanks{}).block<B>()
  .reduce(ReducerWrapper<SumReducer>{})
  .transform(SwapBuffers{});

auto f = flow(executor)
  .while_loop(NotConverged{1e-4f}, body)
  .finalize();
f.submit(initial_state);
executor->launch_tasks();
\end{verbatim}
\end{minipage}
\caption{PageRank Flow composition. The loop body updates ranks and sums their
absolute changes; the GPU repeats it until convergence.}
\Description{A schematic PageRank Flow generates per-vertex work, computes
updated ranks using B cooperating threads, sums absolute rank changes, and
swaps buffers. An enclosing while loop tests the summed change against ten to
the minus four. The host submits the initial state and launches the executor.}
\label{fig:pagerank_code}
\end{figure}

%
%
%

\subsection{From Flow structure to optimized kernels}
\label{sec:api:optimizations}

Operator boundaries and concrete function types determine how a Flow becomes
executable tasks. \sysname forms compatible groups of operations and generates
typed implementations at compile time. At runtime, the executor dispatches
the resulting task instances using their parallelism and available execution
paths. The three optimizations below act on complementary parts of that
mapping.

\para{Task fusion}
Fusion combines compatible adjacent operations so their intermediate values
can pass directly within one task. In the transformation chain introduced
above, the two per-item transformations can execute together without an
intermediate queue insertion or kernel boundary. The compiler can then
optimize their combined computation.
Operations can be fused when their thread configurations are compatible and no
task boundary intervenes. Recursion and loop control require separate task
management, so they introduce boundaries that fusion cannot cross. User
functions must respect the independence and synchronization requirements of
their operators. The interface supplies those requirements rather than asking
the runtime to infer them from arbitrary function bodies.

\para{Kernel specialization}
Concrete function types allow specialized kernels to expose task computations
to the compiler. When the executor selects a specialized execution path, the
kernel invokes the typed computation directly instead of selecting an
implementation through virtual dispatch. Removing that indirection, called
\emph{devirtualization}, enables inlining and optimization of the task body,
including fused operations. The kernel code is generated at compile time;
task instances and the choice of execution path remain dynamic. This is the
specialized dispatch mechanism introduced in \Cref{sec:executor:grouping}.

\para{Hierarchical reduction}
An explicit reduction lets the runtime combine contributions before updating
a shared result. For supported reductions on the specialized path, threads
accumulate local partial results, combine them within thread blocks, and
commit a block result to the shared accumulator. This reduces global atomic
updates relative to committing every contribution separately. The reduction
operator must provide a suitable identity and permit regrouping.
In a transformation--reduction
pipeline, specialization can keep intermediate computation and local
accumulation within the same kernel while preserving the boundary before
subsequent consumers execute.

Together, these mechanisms reduce recurring scheduling and coordination work
while preserving the dependencies expressed by the program. Their benefits
and interactions depend on the workload, as quantified by the ablations in
\Cref{sec:eval:ablation}.

\section{Evaluation}\label{sec:eval}

We now evaluate whether \sysname's bulk-synchronous executor and Flow interface
deliver competitive GPU performance compared to existing tasking systems while
supporting dynamically generated work.\footnote{Source code:
\url{https://github.com/saltsystemslab/andes}} The evaluation addresses
five questions:
\begin{enumerate}[leftmargin=*]
  \item Does \sysname perform well on evolving workloads and remain competitive
    when execution sequences are predetermined?
  \item Do \sysname speedups persist across different workload input structures
    and problem sizes?
  \item When does BSP reduce scheduling and resource costs relative to a
    persistent scheduler?
  \item How does Flows affect execution performance and the complexity of
    framework-specific code?
  \item Can \sysname support a complete model-checking application and compete
    with a specialized GPU implementation?
\end{enumerate}

\subsection{Experimental setup}\label{sec:eval:setup}

\para{Platform and scope}
We evaluate GPU execution on an NVIDIA RTX PRO 6000 Blackwell Server Edition
with 96\,GB of GDDR7 memory and 24,064 CUDA cores, using CUDA 12.8.
The host is an Intel Xeon Gold 6338 system with 64 cores (128 hardware
threads) at 2.00\,GHz, 1008\,GB of memory, and 96\,MiB of L3 cache.
The benchmark suite spans graph analytics,
combinatorial search, sparse linear algebra, dynamic programming, numerical
simulation, and recursive computation, drawing on prior task-runtime and
parallel-computing studies~\cite{Schardl2023,Blumofe1995,Blelloch2020,Belviranli2018}.

\para{Workloads and inputs}
The twelve benchmark suite employs different sources of scheduling demand
(\Cref{tab:eval_workloads}). Recursive search generates new tasks, frontier
algorithms discover subsequent work, and convergence tests determine how many
iterations execute. Fixed wavefronts and dense simulation provide comparisons
where the execution sequence is known. Fibonacci is a synthetic recursion
stress test.

\begin{table}[t]
  \centering
  \footnotesize
  \setlength{\tabcolsep}{3pt}
  \renewcommand{\arraystretch}{1.08}
  \caption{Workload patterns and reference implementations.
  CPU references are marked explicitly.}
  \label{tab:eval_workloads}
  \begin{tabular}{@{}>{\raggedright\arraybackslash}p{0.25\columnwidth}>{\raggedright\arraybackslash}p{0.36\columnwidth}>{\raggedright\arraybackslash}p{\dimexpr0.39\columnwidth-12pt\relax}@{}}
    \toprule
    Benchmark & Execution pattern & Reference \\
    \midrule
    $N$-Queens & Branching search & CUDA solver~\cite{Yao2025} \\
    Karatsuba & Divide and conquer & ParlayLib (CPU)~\cite{Blelloch2020} \\
    Fibonacci & Recursive tasks & ParlayLib (CPU)~\cite{Blelloch2020} \\
    SSSP & Frontier expansion & Gunrock~\cite{Wang2016} \\
    MST & Graph contraction & Gunrock~\cite{Wang2016} \\
    PageRank & Convergence iteration & Gunrock~\cite{Wang2016} \\
    Triangle counting & Intersections; reduction & Gunrock~\cite{Wang2016} \\
    Radix tree & Key-based tree building & ParlayLib (CPU)~\cite{Blelloch2020} \\
    SpGEMM & Sparse stages, $C=A A^T$ & TileSpGEMM~\cite{Niu2022} \\
    Prime Sieve & Sieving; reduction & CUDASieve~\cite{Seizert2021} \\
    Smith--Waterman & Fixed wavefront & Juggler~\cite{Belviranli2018} \\
    MiniWeather & Fixed stencil stages & Our CUDA code \\
    \bottomrule
  \end{tabular}
\end{table}


The main graph comparison uses Orkut graph. We use additional graphs inputs as
web-Google, roadNet-CA, and LiveJournal from SNAP~\cite{snapnets}. Their sizes
range from 0.88 to 4.0 million vertices and 2.8 to 34.7 million edges. We assign
random edge weights where required. SpGEMM computes $C=A A^T$ on the
\texttt{consph} matrix, with \texttt{scircuit} as a second input, both from
SuiteSparse~\cite{Davis2011}. The main $N$-Queens comparison uses $N=15$, with
a sweep from 14 to 18. Prime Sieve uses $N=10^{10}$, Karatsuba multiplies
$2^{25}$-bit integers, and radix-tree construction uses 100 million random
keys. Fibonacci computes the 26th number recursively. Smith--Waterman uses the
synthetic input and evaluation parameters of Juggler~\cite{Belviranli2018}.
MiniWeather simulates a rising thermal bubble on a $2000\times2000$ grid
covering a $20\,\mathrm{km}\times10\,\mathrm{km}$ domain. The simulation advances
for 10 seconds using 0.0167-second time steps, a three-stage Runge--Kutta
scheme, and dimension splitting along $x$ and $z$.

\para{Comparison systems}
We compare \sysname against both seven parallel programming frameworks and
optimized, application-specific implementations, including hand-tuned GPU codes
(\Cref{tab:eval_workloads}). The framework comparisons test performance under
alternative execution and programming models, and the specialized references
test whether a general tasking runtime can compete with implementations
tailored to individual workloads. Together, these comparisons assess whether
\sysname's performance holds across a broad range of runtime designs and
application-specific optimizations.

\stf~\cite{Augonnet2024}, Taskflow~\cite{Huang2022}, and
Mustard~\cite{Turimbetov2025} test alternative GPU task-execution approaches,
including Mustard's device-side orchestration.
StarPU~\cite{Augonnet2010}, Legion~\cite{Bauer2012}, and IRIS~\cite{Kim2021}
test the overhead of broader heterogeneous runtimes in our single-GPU setting.
Kokkos~\cite{Edwards2014} provides a performance-portable programming comparison.
The controlled BSP--persistent-scheduler experiment separately measures
scheduling and resource costs under matched task workloads.

The reference comparisons distinguish GPU implementations from CPU baselines.
The Karatsuba,
radix-tree, and Fibonacci references use ParlayLib on 128 CPU threads because
we did not find GPU references for those benchmarks. Those comparisons include
a hardware difference. The remaining references execute on the GPU. For
MiniWeather~\cite{miniWeather}, we implement the CUDA reference and the \stf
port because the published \stf implementation was unavailable.

\para{Measurement and tuning}
Framework ports share computational kernels, input loaders, and correctness
checks. Their runtimes determine scheduling and the application of supported
optimizations. The ports time the same region, including schedule or graph
construction and output allocation. Each run uses one warm-up followed by
five measured executions, summarized by their median, with CUDA modules
loaded eagerly. Where experiments repeat complete runs, the corresponding
tables specify the aggregation, the $N$-Queens sweep averages two round
medians, as do the SSSP, triangle-counting, and MST rows of the graph-input
table, whereas SpGEMM and that table's PageRank rows take the median of five
round medians.

We tune each framework, including \sysname, by sweeping its performance
parameters and selecting the configuration with the lowest median time for
each main benchmark. Additional graph inputs retain each framework's
Orkut-tuned configuration, and the $N$-Queens sweep retains its $N=15$
configuration, testing performance beyond the tuning input. Optimization
ablations hold \sysname's tuned parameters fixed while changing the enabled
optimizations. Timeouts and unsupported configurations are identified in the
results.

\subsection{Performance across workloads}\label{sec:eval:performance}

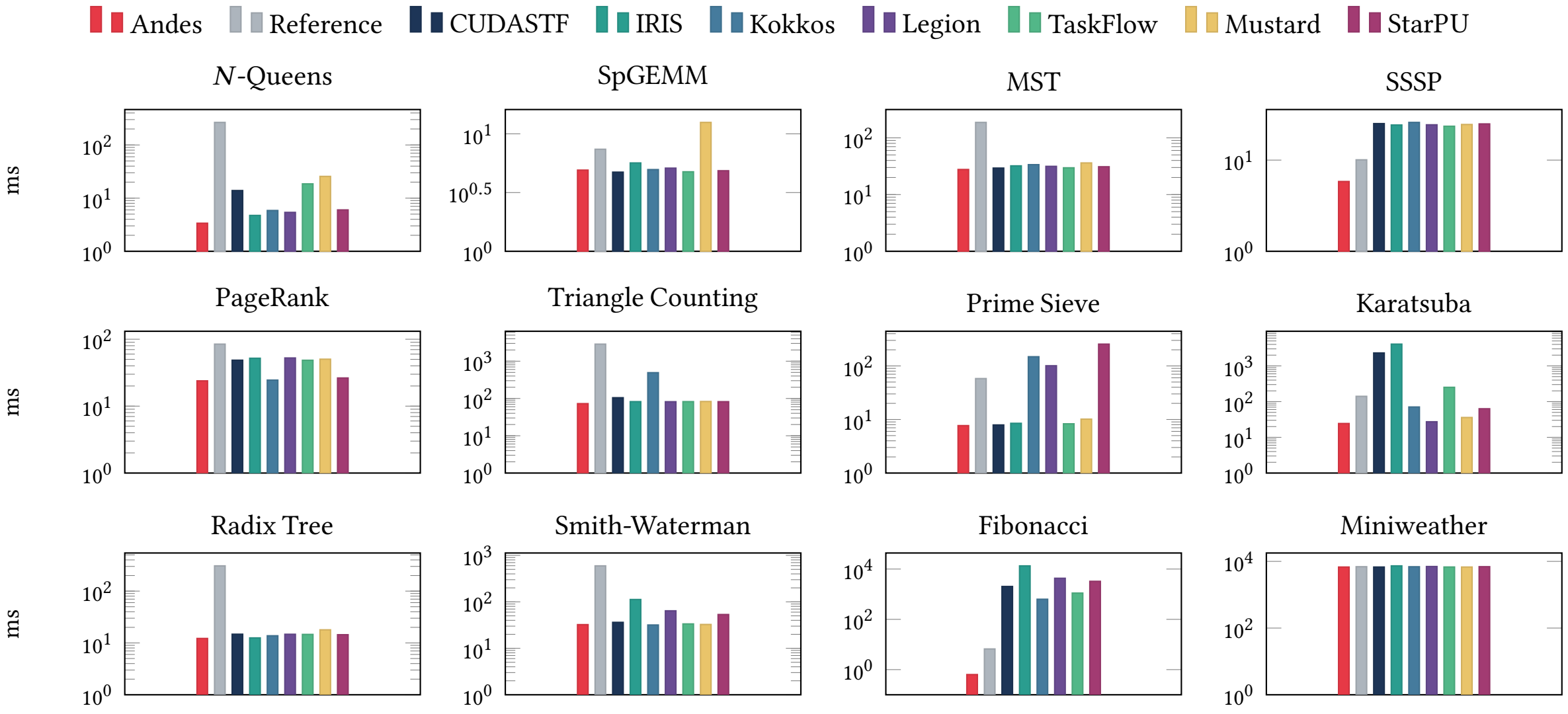
\begin{figure*}
    \centering

    \ref{resultLegend}

    \centering
\renewcommand{\gpucol}{rtx6000}
\begin{tikzpicture}
\pgfplotsset{every axis/.append style={ybar, bar width=3pt}}
\begin{groupplot}[
    group style={group size=4 by 3, horizontal sep=0.85cm, vertical sep=.8cm,
                 ylabels at=edge left},
    width=0.255\textwidth, height=3.0cm,
    ymode=log, ymin=1, log origin=infty,
    symbolic x coords={bench}, xtick=\empty,
    title style={font=\small, yshift=-1ex},
    ylabel={ms}, y label style={font=\footnotesize, at={(-0.32,0.5)}},
    yticklabel style={font=\scriptsize},
    enlarge x limits=1.5,
]
\benchpanellegend{N-Queens}{$N$-Queens}
\benchpanel{SpGEMM}{SpGEMM}
\benchpanel{MST}{MST}
\benchpanel{SSSP}{SSSP}
\benchpanel{PageRank}{PageRank}
\benchpanel{TriangleCounting}{Triangle Counting}
\benchpanel{PrimeSieve}{Prime Sieve}
\benchpanel{Karatsuba}{Karatsuba}
\benchpanel{RadixTree}{Radix Tree}
\benchpanel{SmithWaterman}{Smith-Waterman}
\benchpanel[ymin=0.1]{Fibonacci}{Fibonacci}
\benchpanel{Miniweather}{Miniweather}
\end{groupplot}
\end{tikzpicture}
    
    \caption{Execution times for twelve benchmarks (log scale; lower is better).
    Frameworks use the RTX PRO 6000 at their best tuned settings. Reference
    implementations are listed in \Cref{tab:eval_workloads}; Karatsuba,
    radix tree, and Fibonacci use CPU references. Mustard does not run Fibonacci.}
    \label{fig:all_results}
\end{figure*}

\sysname demonstrates competitive performance across the twelve benchmarks, with
its largest application-benchmark speedup on SSSP. \Cref{fig:all_results}
reports execution times for \sysname, the seven frameworks, and the
application-specific references. \sysname has the lowest reported time on ten
benchmarks and is within 5\% of the fastest framework on SpGEMM and
Smith--Waterman. The size of the advantage varies substantially: SSSP improves
by $4.0\times$, whereas several workloads have small gaps and MiniWeather is
effectively tied.

\para{Evolving work}
SSSP shows the strongest application-benchmark gain when successive frontiers
determine subsequent work. On Orkut, \sysname completes in 5.82\,ms, compared
with 23.50\,ms for Taskflow, the fastest competing framework, and 10.07\,ms for
Gunrock~\cite{Wang2016}. These correspond to speedups of $4.0\times$ and
$1.7\times$, respectively. \sysname generates and dispatches subsequent
frontiers on the GPU. That execution strategy accommodates changing work sets
without requiring the host to choose each subsequent launch. The measured
speedup includes the full execution path rather than isolating host
coordination alone.

Recursive task generation also achieves competitive performance on search and
divide-and-conquer computations. At $N=15$, \sysname solves $N$-Queens in
3.37\,ms, $1.40\times$ faster than IRIS at 4.73\,ms. The comparison includes
adapted framework implementations that process the search through preallocated
frontier buffers, rather than requiring every framework to express the same
recursive control flow. \sysname expresses the search through device-side task
generation. On Karatsuba, where the ports share arithmetic kernels,
\sysname takes 24.34\,ms versus Legion's 27.25\,ms, a $1.12\times$ speedup.
The two results demonstrate that dynamic task generation can support useful
computations without imposing a performance penalty relative to these ports.

Other iterative and tree workloads show smaller differences between the
fastest frameworks. \sysname leads the next framework by $1.06\times$ on MST,
$1.03\times$ on PageRank, and $1.03\times$ on radix-tree construction.
All PageRank implementations, including Gunrock, terminate when the summed
rank change falls below $10^{-4}$. These results establish comparable
performance across additional execution patterns. Dynamically determined work
does not by itself imply a large advantage for \sysname.

\para{Predetermined execution sequences}
\sysname remains competitive when the execution sequence is known, although its
device-side orchestration does not always provide the fastest execution. On
SpGEMM with \texttt{consph}, \sysname takes 4.91\,ms versus 4.72\,ms for \stf,
a 4.1\% increase. Smith--Waterman takes 32.33\,ms versus 31.74\,ms for Kokkos,
a 1.8\% increase. Its fixed anti-diagonal wavefront permits host-driven
implementations to enqueue known work ahead of execution, while \sysname
dispatches device-launched phases. On the longer-running MiniWeather
simulation, \sysname takes 6.75\,s, within 0.1\% of \stf and Mustard. The
results expose modest overheads on the two shorter workloads and near-equal
performance when substantial computation amortizes orchestration.

\para{Application-specific references}
Comparisons with specialized implementations reveal larger gaps than the
framework comparisons on some workloads. Triangle counting takes 72.61\,ms with
\sysname, versus 81.72\,ms for Legion and 2864.45\,ms for Gunrock, $1.13\times$
and $39.4\times$ speedups, respectively. Prime Sieve takes 7.68\,ms, versus
7.90\,ms for \stf and 58.03\,ms for CUDASieve. These comparisons include
differences in application implementation and optimization. The framework
results establish competitiveness among the shared-computation ports. In the
later ablations, we quantify the effects of Flow optimizations within \sysname
(\Cref{sec:eval:ablation}). The CPU references for Karatsuba, radix-tree
construction, and Fibonacci provide additional context in
\Cref{fig:all_results}, with the hardware distinction described in
\Cref{sec:eval:setup}.

\para{Recursive stress test}
Fibonacci demonstrates the extreme scheduling sensitivity of tiny recursive
tasks. \sysname completes in 0.635\,ms versus 629.14\,ms for Kokkos, the
fastest competing framework that completes the benchmark, a roughly $991\times$
speedup. The computation performs little arithmetic per task, so this result
characterizes a task-management stress case. We report it separately from the
application gains rather than treating its magnitude as representative of the
suite.

\subsection{Sensitivity to input structure and size}\label{sec:eval:inputs}

We vary graph inputs, search sizes, and sparse matrices to test whether the
performance observed in \Cref{sec:eval:performance} extends beyond the main
inputs. Graph experiments retain each framework's Orkut-tuned configuration,
and the $N$-Queens sweep retains its $N=15$ configuration. Those comparisons
therefore test performance on new inputs without retuning for each input.

\para{Graph structure}
\sysname's advantage persists across most additional graph inputs, although
its magnitude and the ordering of frameworks depend on the graph.
\Cref{tab:graphs} compares four algorithms on web-Google, roadNet-CA, and
LiveJournal. \sysname has the lowest reported time on ten of the twelve
algorithm--input pairs. SSSP remains faster than the best competing framework
on all three graphs, by $4.9\times$, $1.7\times$, and $2.4\times$, respectively.
PageRank also retains its lead, with speedups of $1.14$--$1.44\times$.
The gains therefore extend beyond the Orkut input used to tune the
implementations.

\begin{table}[t]\centering\scriptsize\setlength{\tabcolsep}{1.7pt}
\caption{Graph benchmarks on three additional inputs (RTX PRO 6000, ms, lower is better)
Fastest times are bold.
\emph{fail} denotes schedule or capacity limits in the tested Mustard ports.}
\label{tab:graphs}
\begin{tabular}{lrrrrrrrr}\toprule
benchmark, graph & \sysname & \stf & TaskFlow & Kokkos & StarPU & Mustard & IRIS & Legion \\\midrule
SSSP, web-Google & \textbf{1.34} & 8.06 & 6.63 & 7.14 & 7.62 & 6.58 & 7.80 & 8.56 \\
SSSP, roadNet-CA & \textbf{11.33} & 352 & 27.04 & 19.48 & 33.50 & fail & 67.11 & 87.00 \\
SSSP, LiveJournal & \textbf{3.92} & 11.43 & 9.36 & 10.37 & 10.54 & 9.98 & 10.64 & 11.05 \\
Tri.\ count, web-Google & \textbf{0.69} & 1.50 & 2.02 & 2.16 & 2.03 & 1.95 & 2.09 & 2.16 \\
Tri.\ count, roadNet-CA & 0.072 & 1.14 & 0.11 & \textbf{0.035} & 0.12 & 0.14 & 0.15 & 0.24 \\
Tri.\ count, LiveJournal & \textbf{6.78} & 11.25 & 13.18 & 68.12 & 13.20 & 25.91 & 13.28 & 13.42 \\
MST, web-Google & 3.53 & 3.97 & 3.43 & 3.80 & 3.35 & \textbf{2.67} & 4.97 & 4.83 \\
MST, roadNet-CA & \textbf{2.69} & 4.05 & 3.39 & 3.08 & 3.94 & fail & 5.61 & 5.44 \\
MST, LiveJournal & \textbf{10.29} & 11.20 & 10.89 & 11.74 & 12.38 & 23.32 & 13.57 & 12.78 \\
PageRank, web-Google & \textbf{2.28} & 5.47 & 5.33 & 3.06 & 4.53 & 5.13 & 9.03 & 8.81 \\
PageRank, roadNet-CA & \textbf{1.27} & 2.46 & 2.02 & 1.83 & 3.16 & 1.93 & 4.12 & 5.59 \\
PageRank, LiveJournal & \textbf{4.87} & 10.10 & 10.17 & 5.57 & 5.66 & 11.48 & 11.83 & 12.19 \\
\bottomrule\end{tabular}
\end{table}

The two exceptions identify inputs on which another execution approach is
more effective. Triangle counting on roadNet-CA takes 0.072\,ms with \sysname
and 0.035\,ms with Kokkos. Although the absolute gap is only $37\,\mu$s,
\sysname takes about twice as long on this short computation. On web-Google,
MST takes 3.53\,ms with \sysname versus 2.67\,ms with Mustard, a 32\% increase.
The same algorithms favor \sysname on other inputs, showing that the
workload name alone does not predict which runtime will be fastest.
The failed Mustard entries reflect fixed schedule or capacity limits in the
tested ports.

\para{Search size}
\sysname maintains its lead as the $N$-Queens search grows, without retuning
the framework configurations (\Cref{tab:nqueens_sizes}). From $N=14$ to
$N=18$, its execution time rises from 0.81\,ms to 892\,ms, while its speedup
over the fastest competing framework ranges from $1.3\times$ to $1.6\times$.
At $N=18$, \sysname completes in 0.892\,s versus 1.391\,s for IRIS. The
Mustard port exceeds the 60\,s cutoff. The hand-tuned CUDA reference completes
in 1.695\,s, narrowing \sysname's advantage over that reference to $1.9\times$.
The framework advantage thus persists across the tested search sizes, while
the much larger reference speedup at $N=15$ is input-dependent.

\begin{table}[t]\centering\scriptsize\setlength{\tabcolsep}{2pt}
\caption{$N$-Queens at five board sizes (RTX PRO 6000, ms, mean of two rounds of the median of 5 runs;
every system at its tuned $N=15$ setting; fastest in bold; 60\,s cutoff per run).}
\label{tab:nqueens_sizes}
\begin{tabular}{lrrrrrrrrr}\toprule
$N$ & Hand & \sysname & \stf & TaskFlow & Kokkos & StarPU & Mustard & IRIS & Legion \\\midrule
14 & 303 & \textbf{0.81} & 10.02 & 13.24 & 1.07 & 1.33 & 11.87 & 1.41 & 1.75 \\
15 & 261 & \textbf{3.37} & 13.35 & 19.31 & 5.90 & 6.05 & 25.92 & 4.75 & 5.52 \\
16 & 295 & \textbf{19.0} & 73.8 & 133.8 & 37.4 & 36.4 & 156.6 & 26.1 & 29.5 \\
17 & 495 & \textbf{131} & 453 & 846 & 287 & 285 & 1076 & 192 & 218 \\
18 & 1695 & \textbf{892} & 1632 & 7207 & 2012 & 1985 & $>$60\,s & 1391 & 1547 \\
\bottomrule\end{tabular}
\end{table}

\para{Matrix structure}
The second SpGEMM matrix changes the leading framework while keeping
\sysname close to the best measured time (\Cref{tab:spgemm}).
On \texttt{consph}, \sysname takes 4.91\,ms, 4.1\% longer than \stf.
On \texttt{scircuit}, \sysname has the lowest reported time at 3.97\,ms,
compared with 4.05\,ms for \stf, a $1.02\times$ speedup.
Both implementations outperform TileSpGEMM on the two matrices.
These results support comparable performance on the tested sparse inputs,
with small framework differences whose direction depends on the matrix.

\begin{table}[t]\centering\scriptsize\setlength{\tabcolsep}{1.7pt}
\caption{SpGEMM ($C=A\cdot A^T$) on two SuiteSparse matrices, measured in one batch (ms, median over 5 rounds of the median of 5 runs; fastest in bold); \Cref{fig:all_results} uses the same consph times. consph: 83K rows, 6.0M nonzeros; scircuit: 171K rows, 0.96M nonzeros.}
\label{tab:spgemm}
\begin{tabular}{lrrrrrrrrr}\toprule
matrix & \sysname & \stf & TaskFlow & Kokkos & StarPU & Mustard & IRIS & Legion & TileSpGEMM \\\midrule
consph & 4.91 & \textbf{4.72} & 4.75 & 4.96 & 4.85 & 12.51 & 5.65 & 5.10 & 7.39 \\
scircuit & \textbf{3.97} & 4.05 & 4.11 & 4.19 & 4.11 & 6.30 & 4.63 & 4.46 & 4.61 \\
\bottomrule\end{tabular}
\end{table}

\subsection{Scheduling costs and the BSP trade-off}\label{sec:eval:bsp}

Controlled task-tree experiments examine scheduling and resource costs
separately from application algorithms and Flow optimizations. We compare
two standalone CUDA schedulers: a BSP implementation that processes one tree
level per phase, and a persistent kernel whose workers obtain tasks from
work-stealing deques. Both assign one warp to each task. The BSP implementation
uses an explicit queue: tasks read their descriptors and atomically reserve
space for their children, including queue-management work in the comparison.
The plotted comparison uses specialized BSP task kernels and virtual task
dispatch in the persistent scheduler; it therefore measures both scheduling
and dispatch choices. Both schedulers use device-side launches on the same
RTX PRO 6000, with CUDA events measuring execution time.

The task trees vary the amount of ready work and the computation per task.
For the scheduling-cost experiment, each internal task creates either eight
or two children (fanout $f=8$ or $f=2$), and task bodies perform almost no
computation. We vary tree depth, report the median of seven runs, and check
that every task executes exactly once. A separate experiment increases the
task body's register footprint to examine the resources available for
computation.

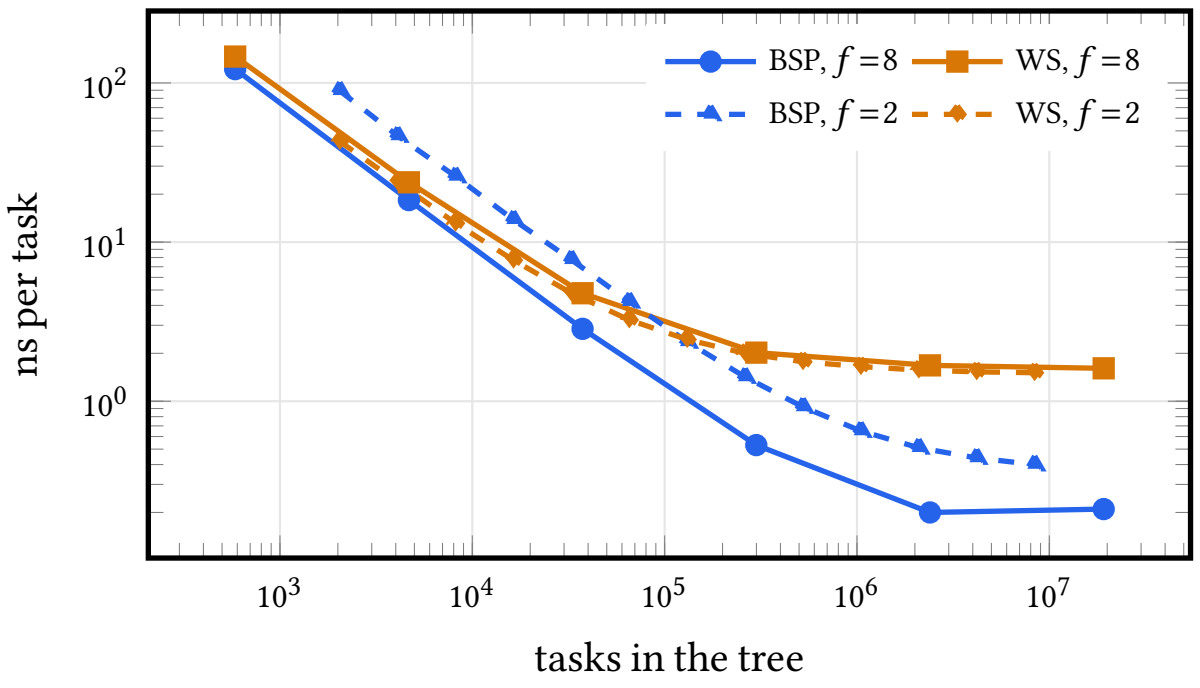
\begin{figure}[t]\centering
\begin{tikzpicture}
\begin{loglogaxis}[width=\columnwidth, height=5.2cm,
  xlabel={tasks in the tree}, ylabel={ns per task},
  grid=major, grid style={black!10},
  legend columns=2,
  legend style={font=\scriptsize, at={(0.98,0.98)}, anchor=north east,
                draw=none, fill=white, cells={anchor=west}},
  tick label style={font=\scriptsize}, label style={font=\small},
  line width=1pt, mark size=1.6pt]
\addplot[color=exeC, mark=*] coordinates {(585,122.15) (4681,18.36) (37449,2.85) (299593,0.53) (2396745,0.20) (19173961,0.21)};
\addlegendentry{BSP, $f=8$}
\addplot[color=recC, mark=square*] coordinates {(585,146.49) (4681,23.75) (37449,4.77) (299593,2.02) (2396745,1.68) (19173961,1.61)};
\addlegendentry{WS, $f=8$}
\addplot[color=exeC, dashed, mark=triangle*] coordinates {(2047,89.25) (4095,46.43) (8191,25.85) (16383,13.81) (32767,7.74) (65535,4.22) (131071,2.36) (262143,1.42) (524287,0.92) (1048575,0.65) (2097151,0.51) (4194303,0.44) (8388607,0.40)};
\addlegendentry{BSP, $f=2$}
\addplot[color=recC, dashed, mark=diamond*] coordinates {(2047,42.86) (4095,23.76) (8191,13.13) (16383,7.69) (32767,4.78) (65535,3.24) (131071,2.44) (262143,2.00) (524287,1.77) (1048575,1.65) (2097151,1.57) (4194303,1.53) (8388607,1.51)};
\addlegendentry{WS, $f=2$}
\end{loglogaxis}
\end{tikzpicture}
\caption{Time per task for near-empty bodies at fanouts $f=8$ and $f=2$.
BSP uses explicit queues and specialized task kernels; WS uses work stealing
with virtual task dispatch. Lower is better.}
\label{fig:bsp_throughput}
\vspace{-6pt} 
\end{figure}

\para{Scheduling cost}
BSP amortizes scheduling effectively when each task generates a broad next
level of work. For fanout eight, queued BSP executes the tree
$1.2$--$8.3\times$ faster than the persistent scheduler
(\Cref{fig:bsp_throughput}). At 19.2 million tasks, execution takes 3.98\,ms
with BSP and 30.89\,ms with work stealing. Phase-based execution with
specialized kernels therefore runs faster in this configuration despite
requiring separate launches.

With two children per internal task, work stealing is faster for the smaller
trees, through 65,535 tasks. BSP first becomes faster at 131,071 tasks and
reaches a $3.78\times$ advantage at 8.4 million tasks: 3.36\,ms versus
12.70\,ms for work stealing. Compared with a similarly sized fanout-eight
tree, the binary tree has more levels and a larger fraction of tasks that
create children, increasing both phase transitions and queue reservations.
The crossover shows that enough work is needed to amortize these costs.

\para{Registers and parallelism}
Specialized BSP kernels leave more registers available for concurrent task
execution than the persistent kernel with virtual dispatch. On the
fanout-eight tree with 19.2 million tasks, the persistent kernel requires
113--205 more registers per thread than queued BSP
(\Cref{tab:bsp_regs_mem}). With 32 live values in the task body, BSP uses
48 registers per thread and permits 40 resident warps per multiprocessor.
Work stealing uses 222 registers and permits 8 warps. BSP completes in
8.71\,ms versus 34.18\,ms, a $3.92\times$ speedup. At 96 live values,
BSP permits 16 resident warps versus 8 and remains $2.17\times$ faster.
These occupancy limits reflect both scheduling and dispatch choices.

A control with virtual dispatch in both schedulers shows a scheduling benefit
even at equal occupancy limits. For the 19.2-million-task tree with near-empty
bodies, both kernels use 222 registers per thread and permit 8 resident warps
per multiprocessor. BSP takes 16.08\,ms versus 30.89\,ms for work stealing,
a $1.92\times$ speedup.

\begin{table}[t]\centering\small
\caption{Queued BSP vs.\ work stealing with virtual dispatch (WS), fanout eight.
Top: registers and occupancy limits for a 19M-task tree whose body holds $R$
values in registers. Bottom: task-kernel memory traffic per task
(Nsight Compute, 2.4M tasks, $R=0$).}
\label{tab:bsp_regs_mem}
\resizebox{\columnwidth}{!}{%
\begin{tabular}{rccrrr}\toprule
$R$ & regs BSP / WS & warps/SM BSP / WS & BSP ms & WS ms & WS/BSP \\ \midrule
0 & 17 / 222 & 48 / 8 & 3.98 & 30.89 & 7.76$\times$ \\
32 & 48 / 222 & 40 / 8 & 8.71 & 34.18 & 3.92$\times$ \\
96 & 109 / 222 & 16 / 8 & 22.32 & 48.47 & 2.17$\times$ \\
\midrule
\multicolumn{3}{l}{per task} & BSP & WS & WS/BSP \\ \midrule
\multicolumn{3}{l}{L2 bytes} & 37 & 572 & 16$\times$ \\
\multicolumn{3}{l}{L2 atomic sectors} & 0.13 & 0.06 & 0.46$\times$ \\
\multicolumn{3}{l}{DRAM bytes} & 12.0 & 4.3 & 0.36$\times$ \\
\bottomrule\end{tabular}
}
\end{table}

\para{Memory traffic}
%
BSP reduces total L2 traffic while increasing atomic-sector traffic and
traffic to device memory. For the fanout-eight tree with 2.4 million
near-empty tasks, Nsight Compute records 37 L2 bytes per task for BSP versus
572 for work stealing, but 0.13 versus 0.06 L2 atomic sectors and
12.0 versus 4.3 DRAM bytes per task. BSP's phase queues require writes and
reads of task descriptors. The measured memory benefit is therefore lower
total L2 traffic, rather than fewer atomic accesses or DRAM transfers.
These counters cover task-processing kernels in a separate host-launched
profiling run; the timing results above use device-side launches.

\para{Scope of the trade-off}
The experiments establish an advantage for BSP over the persistent scheduler
with virtual task dispatch on the tested fanout-eight
trees and larger fanout-two trees, while work stealing wins on smaller
fanout-two trees. The results support grouping ready work into phases and
specializing task kernels, with benefits that depend on task structure and
resource demand. 
\subsection{Performance and code complexity of Flows}
\label{sec:eval:flows}
\label{sec:eval:ablation}
\label{sec:eval:complexity}

We evaluate Flows through two complementary measurements: optimization
ablations quantify the performance effects of the structure it exposes, and
code-complexity scores characterize the framework-specific implementations.
The ablations retain the same application code, inputs, and tuned parameters
while changing which runtime optimizations are enabled.

\para{Optimization contributions}
We evaluate eight combinations of fusion (F), devirtualized dispatch for task
specialization (D), and hierarchical reduction (R), using the mechanisms
described in \Cref{sec:api}.
\Cref{fig:ablation} normalizes each configuration's median runtime to the
all-enabled configuration. Each median uses five runs in the same measurement
round. PageRank uses the final
convergence criterion from \Cref{sec:eval:performance}. Every executable
configuration passes its correctness check.

\begingroup
\definecolor{ablbetter}{HTML}{B5D5E8}
\definecolor{ablmild}{HTML}{FDE8CA}
\definecolor{ablmedium}{HTML}{F9C57E}
\definecolor{ablhigh}{HTML}{EFA34E}
\definecolor{ablhighest}{HTML}{DD7F29}
\pgfplotstableread[col sep=comma,string type,row sep=crcr]{
benchmark,all,F,D,R,FD,FR,DR,off\\
n_queens,3.374112,5.136704,4.132736,3.330944,5.182336,5.141568,4.109024,5.196096\\
spgemm,4.886861,14.910568,13.817682,4.886043,15.286041,14.909780,13.810984,15.283186\\
mst,27.311996,27.169847,25.617191,27.718924,27.032677,26.836319,25.133236,26.946951\\
sssp,5.752608,5.708608,5.720384,5.684192,5.691968,5.702144,5.695840,5.739808\\
pagerank,23.834154,23.843807,23.851950,23.845573,23.840181,23.843596,23.841980,23.849300\\
tricount,72.540482,572.629211,72.311554,410.848236,573.028442,572.635071,411.343506,572.971741\\
prime_sieve,7.660096,152.457367,143.800415,8.908384,153.195740,152.474075,145.551865,153.187592\\
karatsuba,24.341099,24.306564,24.339588,24.347294,24.281981,24.252834,24.360222,24.371027\\
radix_tree,12.223820,53.571,33.231930,12.205856,54.029,53.547,33.231224,54.007\\
smith_waterman,32.235088,32.243160,32.262325,32.251106,32.246094,32.258652,32.236607,32.253139\\
fibonacci,0.635004,0.630585,0.632345,0.627096,0.630599,0.629661,0.622730,0.637899\\
miniweather,6754.808594,6754.546875,6754.187500,6754.332520,6754.130859,6754.085938,6754.306641,6754.332520\\
}\abldata

\pgfmathsetlengthmacro{\ablcellwidth}{(\columnwidth-73pt)/7}
\def\ablmissing{n/a}
\newcommand{\ablrow}[2]{%
  \node[anchor=east,inner sep=2pt] at (0,-#1) {#2};
  \pgfplotstablegetelem{#1}{all}\of\abldata
  \edef\ablbase{\pgfplotsretval}%
  \foreach \ablcol [count=\ablx from 0] in {F,D,R,FD,FR,DR,off}{%
    \pgfplotstablegetelem{#1}{\ablcol}\of\abldata
    \edef\ablvalue{\pgfplotsretval}%
    \ifx\ablvalue\ablmissing
      \def\ablfill{black!12}\def\abltext{n/a}%
    \else
      \pgfmathsetmacro{\ablratio}{\ablvalue/\ablbase}%
      \pgfmathtruncatemacro{\ablbin}{\ablratio<0.995 ? 0 : (\ablratio<1.005 ? 1 : (\ablratio<2 ? 2 : (\ablratio<5 ? 3 : (\ablratio<10 ? 4 : 5))))}%
      \ifcase\ablbin\def\ablfill{ablbetter}\or\def\ablfill{white}\or\def\ablfill{ablmild}\or\def\ablfill{ablmedium}\or\def\ablfill{ablhigh}\or\def\ablfill{ablhighest}\fi
      \pgfmathtruncatemacro{\ablprecision}{\ablratio<10 ? 2 : 1}%
      \def\abltext{\pgfmathprintnumber[fixed,fixed zerofill,precision=\ablprecision]{\ablratio}x}%
    \fi
    \filldraw[fill=\ablfill,draw=black!15,line width=0.25pt]
      (\ablx,-#1-0.5) rectangle (\ablx+1,-#1+0.5);
    \node[inner sep=0pt] at (\ablx+0.5,-#1) {\abltext};
  }%
}
\newdimen\ablbarL\newdimen\ablbarR
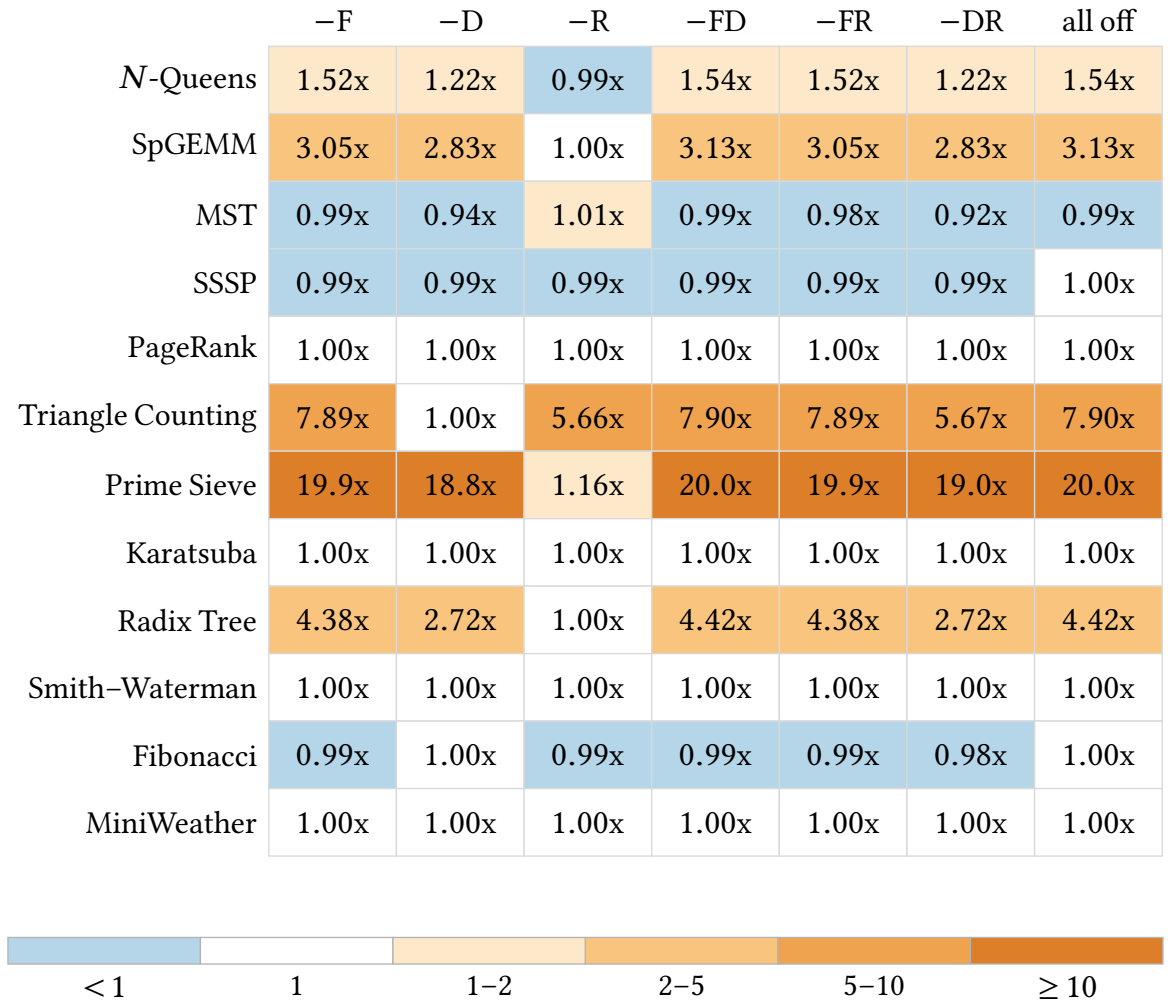
\begin{figure}[t]
\centering
\begin{tikzpicture}[x=\ablcellwidth,y=12.7pt,font=\scriptsize]
  \foreach \ablhead [count=\ablx from 0] in {$-$F,$-$D,$-$R,$-$FD,$-$FR,$-$DR,all off} {
    \node[anchor=south,inner sep=2pt] at (\ablx+0.5,0.55) {\ablhead};
  }
  \ablrow{0}{$N$-Queens}
  \ablrow{1}{SpGEMM}
  \ablrow{2}{MST}
  \ablrow{3}{SSSP}
  \ablrow{4}{PageRank}
  \ablrow{5}{Triangle Counting}
  \ablrow{6}{Prime Sieve}
  \ablrow{7}{Karatsuba}
  \ablrow{8}{Radix Tree}
  \ablrow{9}{Smith--Waterman}
  \ablrow{10}{Fibonacci}
  \ablrow{11}{MiniWeather}
  \pgfextractx{\ablbarL}{\pgfpointanchor{current bounding box}{south west}}%
  \pgfextractx{\ablbarR}{\pgfpointanchor{current bounding box}{north east}}%
  \pgfmathsetlengthmacro{\ablbinw}{(\ablbarR-\ablbarL)/6}%
  \begin{scope}[shift={(\ablbarL,-13.1*12.7pt)},x=\ablbinw,y=1pt]
    \foreach \ablfill/\abllabel [count=\ablx from 0] in
      {ablbetter/{$<1$},white/{1},ablmild/{1--2},ablmedium/{2--5},ablhigh/{5--10},ablhighest/{$\geq10$}} {
      \filldraw[fill=\ablfill,draw=black!30,line width=0.25pt] (\ablx,0) rectangle (\ablx+1,5);
      \node[anchor=north,inner sep=2pt] at (\ablx+0.5,0) {\abllabel};
    }
  \end{scope}
\end{tikzpicture}
\caption{Runtime relative to all optimizations enabled (lower is better).
$-$ disables fusion (F), devirtualized dispatch (D), or hierarchical
reduction (R). Colors group runtime ratios.}
\label{fig:ablation}
\vspace{-6pt} 
\end{figure}
\endgroup


Fusion and specialization provide the largest benefits on workloads whose
execution can be reorganized into efficient task kernels. Relative to the
configuration with all optimizations enabled, disabling fusion increases Prime
Sieve's runtime by $19.9\times$, triangle counting's by $7.9\times$,
radix-tree construction's by $4.4\times$, SpGEMM's by $3.1\times$, and $N$-Queens' by $1.52\times$. Disabling devirtualized
dispatch increases runtime by $18.8\times$ on Prime Sieve, $2.8\times$ on
SpGEMM, and $2.7\times$ on radix-tree construction. These effects show the
importance of both combining compatible operations and exposing their
computations through specialized dispatch.

Hierarchical reduction is particularly important when many tasks contribute
to one result. Disabling it increases execution time for triangle counting from 72.54\,ms
to 410.85\,ms, a $5.7\times$ slowdown. The optimized implementation combines
partial counts within thread blocks before updating the shared result,
reducing the number of global atomic updates.

The optimization effects often overlap rather than contributing independent
speedup factors. On Prime Sieve, disabling fusion or devirtualization alone
increases execution time from 7.66\,ms to 152.46\,ms or 143.80\,ms,
respectively. Disabling both gives 153.20\,ms, close to the fusion-disabled
time. Each single-toggle result therefore measures an optimization's
contribution with the other optimizations enabled. 

The benefits depend on the workload, and enabling every optimization is not
always fastest. SSSP, PageRank, Karatsuba, Smith--Waterman, Fibonacci, and
MiniWeather vary by less than 2\% relative to the all-enabled configuration.
MST reaches its lowest time with devirtualization and hierarchical reduction
disabled: 25.13\,ms versus 27.31\,ms, an 8.0\% reduction.
In particular, the large SSSP speedup in \Cref{sec:eval:performance} is not
explained by these three toggles.

%

\para{Code complexity}
Flows also yields lower aggregate control-flow complexity in the tested
framework-specific code. We use Campbell's Cognitive Complexity
metric~\cite{Campbell2018}, which scores control-flow structure and nesting,
excluding computational kernels, input loaders, and correctness checks shared
verbatim across ports. Our CUDA-aware analyzer reproduces the reference
SonarQube scores on ten host-only validation programs. the analyzer and
validation suite are included in the artifact.

\begingroup
\pgfplotstableread[col sep=comma, string type,row sep=crcr]{
benchmark,andes,kokkos,iris,starpu,taskflow,cudastf,mustard,legion\\
fibonacci,7,17,18,10,6,6,44,17\\
karatsuba,35,40,44,19,21,25,136,89\\
n_queens,34,126,94,120,71,76,94,57\\
mst,85,196,130,119,115,114,123,118\\
sssp,15,28,35,28,22,17,47,32\\
pagerank,42,33,44,28,28,28,65,42\\
tricount,23,44,49,39,38,36,78,48\\
spgemm,28,26,48,30,27,25,80,41\\
prime_sieve,31,48,50,52,45,45,88,74\\
radix_tree,60,78,116,76,70,72,101,81\\
smith_waterman,27,27,33,26,28,25,58,18\\
miniweather,57,52,73,64,58,66,92,70\\
TOTAL,444,715,734,611,529,535,1006,687\\
}\cctable

\pgfplotstablegetrowsof{\cctable}
\pgfmathtruncatemacro\ccmaxrow{\pgfplotsretval-1}

\def\ccsyslist{andes,cudastf,iris,kokkos,legion,taskflow,mustard,starpu}

\foreach \ccidx in {0,...,\ccmaxrow}{%
  \pgfplotstablegetelem{\ccidx}{benchmark}\of\cctable \edef\ccb{\pgfplotsretval}%
  \foreach \s in \ccsyslist{%
    \pgfplotstablegetelem{\ccidx}{\s}\of\cctable \edef\ccv{\pgfplotsretval}%
    \expandafter\xdef\csname cc@\ccb @\s\endcsname{\ccv}%
  }%
}

\newcommand{\cctotal}[2]{%
  \addplot[fill=black!28,draw=none] coordinates {(\csname cc@TOTAL@#2\endcsname,#1)};
}
\newcommand{\ccrelative}[2]{%
  \xdef\ccbest{1000000}%
  \foreach \s in {cudastf,iris,kokkos,legion,taskflow,mustard,starpu}{%
    \edef\ccval{\csname cc@#2@\s\endcsname}%
    \ifnum\ccval<\ccbest\relax\xdef\ccbest{\ccval}\fi
  }%
  \pgfmathsetmacro{\ccratio}{\csname cc@#2@andes\endcsname/\ccbest}%
  \addplot[only marks,mark=*,color=andescol,mark size=2pt,
    point meta=x,
    nodes near coords={\pgfmathprintnumber[fixed,fixed zerofill,precision=2]{\pgfplotspointmeta}},
    every node near coord/.append style={anchor=west,font=\scriptsize,xshift=3pt}]
    coordinates {(\ccratio,#1)};
}
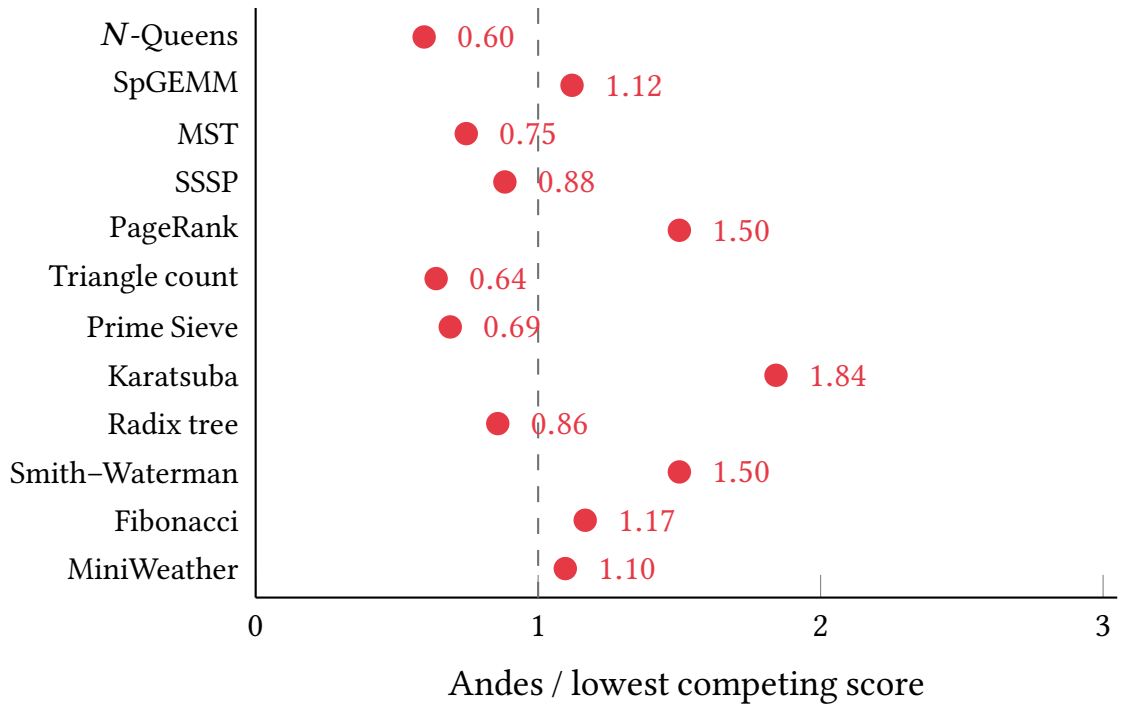
\begin{figure}[t]
\centering
\begin{tikzpicture}

\begin{axis}[
    scale only axis,width=\dimexpr\columnwidth-79pt\relax,height=3.9cm,
    xmin=0,xmax=3.05,xtick={0,1,2,3},
    ymin=-0.6,ymax=11.6,y dir=reverse,
    ytick={0,...,11},
    yticklabels={$N$-Queens,SpGEMM,MST,SSSP,PageRank,Triangle count,Prime Sieve,
      Karatsuba,Radix tree,Smith--Waterman,Fibonacci,MiniWeather},
    tick label style={font=\scriptsize},
    xlabel={\sysname{} / lowest competing score},xlabel style={font=\footnotesize},
    axis x line*=bottom,axis y line*=left,ytick style={draw=none},
]
\draw[black!55,dashed] (axis cs:1,-0.6) -- (axis cs:1,11.6);
\ccrelative{0}{n_queens}
\ccrelative{1}{spgemm}
\ccrelative{2}{mst}
\ccrelative{3}{sssp}
\ccrelative{4}{pagerank}
\ccrelative{5}{tricount}
\ccrelative{6}{prime_sieve}
\ccrelative{7}{karatsuba}
\ccrelative{8}{radix_tree}
\ccrelative{9}{smith_waterman}
\ccrelative{10}{fibonacci}
\ccrelative{11}{miniweather}
\end{axis}
\end{tikzpicture}
\caption{Cognitive complexity of framework-specific code (lower is better).
Ratios below one favor \sysname; the competing framework can differ by workload.}
\label{fig:code_complexity}
\vspace{-8pt} 
\end{figure}
\endgroup

\sysname's aggregate score is 444, compared with 529 for Taskflow, the
next-lowest system. \sysname has the lowest score on six of twelve benchmarks
(\Cref{fig:code_complexity}), but not on every workload: PageRank scores 42 with
\sysname versus 28 with several frameworks. These measurements characterize
the implementations' source-level control flow. They remain sensitive to
control flow encapsulated by APIs and do not measure development time or
programmer comprehension.
\subsection{Case study: Rumur model checking}\label{sec:eval:rumur}

The Rumur port tests whether \sysname can support dynamically generated work
within a complete verification application. Model checking explores reachable
system states to check properties of concurrent protocols, including
cache-coherence and synchronization protocols~\cite{murphi,Stern1997,Wijs2014}. Processing a state
generates successors, while duplicate detection determines which successors
require further exploration. The application therefore combines evolving
parallel work with state storage and irregular memory access.

\para{Backend integration}
Rumur~\cite{Rumur} translates a Mur$\phi$ model into a C program that implements
a verifier. We modify its code generation backend to emit an \sysname-based
implementation of state exploration. The generated program expresses
exploration through Flows and delegates task execution to the GPU-resident
executor. Model-specific transition computations remain part of the generated
program. The integration exercises the programming interface and executor
together in an application whose reachable work is discovered during execution.
The port supports counterexample traces, deadlock detection, assertions,
liveness and cover properties, linear temporal logic (LTL) checking, weak
fairness, symmetry reduction, and partial-order reduction.

\para{Comparison conditions}
We compare \sysname-Rumur with GPUExplore 3.0~\cite{Wijs2023}, a specialized
GPU state-space exploration tool, and the original CPU Rumur implementation
using 128 threads. The five model instances cover Peterson's mutual-exclusion
protocol, Dining Philosophers, MESI cache coherence ($N=24$), Anderson's queue lock, and
the Mellor-Crummey--Scott (MCS) queue lock. 

We measure exploration throughput on matching reachable state
spaces, with partial-order and symmetry reductions disabled. These reductions
can reduce the exploration work by eliminating equivalent execution orders or
states. We report millions of states explored per second. The measurements
characterize exploration performance, not the cost of every supported
verification feature.


\begin{table}[t]
    \centering
    \small
    \setlength{\tabcolsep}{2pt}
    \caption{State-exploration throughput across five protocols (millions of
    states/s; higher is better). Rumur uses 128 CPU threads; the other
    implementations execute on the GPU.}
    \label{tab:model_checking}
    \begin{tabular}{lrrrr}
        \toprule
        & \multicolumn{3}{c}{Throughput (M states/s)} & \\
        \cmidrule(lr){2-4}
        Protocol & \makecell{\sysname-\\Rumur} & \makecell{GPUExp.\\3.0} & \makecell{Rumur\\(CPU)}
                 & \makecell{Speedup\\vs.\ GPUExp.} \\
        \midrule
        Peterson            & \textbf{791.5} & 106.0 & 5.7  & 7.5$\times$ \\
        Dining Philosophers & \textbf{528.9} & 21.8  & 3.3  & 24.3$\times$ \\
        MESI $N{=}24$       & \textbf{184.4} & 8.7   & 0.03 & 21.2$\times$ \\
        Anderson            & \textbf{627.8} & 98.8  & 5.2  & 6.4$\times$ \\
        MCS                 & \textbf{877.6} & 118.6 & 5.3  & 7.4$\times$ \\
        \bottomrule
    \end{tabular}
    \vspace{-6pt} 
\end{table}

\para{Exploration throughput}
\sysname-Rumur outperforms GPUExplore 3.0 on all five model instances, with
throughput improvements of $6.4$--$24.3\times$
(\Cref{tab:model_checking,fig:intro_model_checking}). Dining Philosophers shows
the largest relative gain: 528.9 million states/s versus 21.8 million states/s,
a $24.3\times$ improvement. MESI reaches 184.4 million states/s versus
8.7 million states/s, a $21.2\times$ improvement. The highest absolute
throughput is on MCS, where \sysname-Rumur explores 877.6 million states/s
versus 118.6 million states/s for GPUExplore, a $7.4\times$ improvement.
The CPU results provide additional context, with a hardware difference as well
as a change in execution backend.

The application results establish that a general GPU runtime can outperform a
specialized exploration engine across the tested protocols. The comparison
includes the generated transition code, state management, and execution
strategy of each implementation. 
The port demonstrates the practical benefit of integrating dynamic task
execution using Flow API in a complete application.

\section{Conclusion}\label{sec:conclusion}

\sysname combines dynamic task generation with bulk-synchronous GPU execution
to amortize scheduling across groups of tasks. Flows exposes computation
structure and dependencies, allowing the runtime to fuse operations,
specialize kernels, and optimize reductions. Controlled experiments and
ablations identify both the benefits and the workload-dependent limits of
these choices.

Across twelve benchmarks, \sysname delivers comparable or better performance
than competing tasking frameworks, including a $4.0\times$ speedup on
single-source shortest paths over the fastest competing framework. The Rumur
port extends the benefits to a complete verification application, achieving
$6.4$--$24.3\times$ higher exploration throughput than GPUExplore 3.0.

The results show that dynamic work discovery can coexist with bulk execution
and compile-time kernel specialization. The benefit depends on enough ready
work to amortize phase transitions. In the binary-tree experiment, persistent
scheduling wins on smaller trees, while BSP becomes faster as the trees grow.
Flows complements this execution choice by exposing dependencies and computation
structure, allowing the runtime to optimize task kernels while discovering work
on the GPU.

\FloatBarrier
\bibliographystyle{ACM-Reference-Format}
\bibliography{bibliography}


\end{document}